\documentclass[sigconf,nonacm]{acmart}

\AtBeginDocument{%
  }

\usepackage{subcaption}
\usepackage[acronym,nomain,nopostdot,nogroupskip]{glossaries}
\glsdisablehyper

\providecommand{\enquote}[1]{``#1''}

\newenvironment{loosepar}{\emergencystretch=1em\relax}{\par}

\AtBeginDocument{}

\usepackage{xcolor}

\makeatletter
\newif\ifanonpaper
\if@ACM@anonymous \anonpapertrue \else \anonpaperfalse \fi
\makeatother
\newcommand{\anonvariant}[2]{\ifanonpaper #1\else #2\fi}
\usepackage{tikz}
\usetikzlibrary{arrows.meta}
\tikzset{sra/.style={red, line width=1.1pt, rounded corners=2pt},
         sraarrow/.style={red, line width=1.4pt, -{Stealth[length=7pt, width=6pt]}}}

\makeatletter
\newlength{\figcol}
\newlength{\figfull}
\newlength{\sraH}   
\newcommand{\figbox}[2]{%
  \setlength{\figcol}{\linewidth}%
  \setlength{\figfull}{\linewidth}%
  \if@ACM@manuscript
    \setlength{\figcol}{241.14749pt}%
  \fi
  #2}
\if@ACM@manuscript

\fi
\makeatother

\newlength{\bgcolwidth}
\makeatletter
\if@ACM@manuscript \else \fi
\makeatother

\newacronym{aaf}{AAF}{Advanced Authoring Format}
\newacronym{aax}{AAX}{Avid Audio eXtension}
\newacronym{adr}{ADR}{automated dialogue replacement}
\newacronym{ai}{AI}{artificial intelligence}
\newacronym{api}{API}{application programming interface}
\newacronym{clap}{CLAP}{Contrastive Language--Audio Pretraining}
\newacronym{clip}{CLIP}{Contrastive Language--Image Pretraining}
\newacronym{csi}{CSI}{Creativity Support Index}
\newacronym{cst}{CST}{creativity support tool}
\newacronym{daw}{DAW}{digital audio workstation}
\newacronym{ddpm}{DDPM}{denoising diffusion probabilistic model}
\newacronym{dit}{DiT}{diffusion transformer}
\newacronym{dl}{DL}{deep learning}
\newacronym{gan}{GAN}{generative adversarial network}
\newacronym{gdpr}{GDPR}{General Data Protection Regulation}
\newacronym{gpu}{GPU}{graphics processing unit}
\newacronym{ldm}{LDM}{latent diffusion model}
\newacronym{ml}{ML}{machine learning}
\newacronym{n/a}{N/A}{not applicable}
\newacronym{pcm}{PCM}{pulse-code modulation}
\newacronym{peou}{PEOU}{perceived ease of use}
\newacronym{ptsl}{PTSL}{Pro Tools Scripting Layer}
\newacronym{pu}{PU}{perceived usefulness}
\newacronym{ra}{RM-ANOVA}{repeated-measures analysis of variance}
\newacronym{rq}{RQ}{research question}
\newacronym{sfx}{SFX}{sound effects}
\newacronym{sus}{SUS}{System Usability Scale}
\newacronym{t2a}{T2A}{text-to-audio}
\newacronym{tam}{TAM}{Technology Acceptance Model}
\newacronym{ui}{UI}{user interface}
\newacronym{v2a}{V2A}{video-to-audio}
\newacronym{wu}{WU}{willingness to use}

\makeatletter
\if@ACM@nonacm
  \setcopyright{none}
\else
  \setcopyright{acmlicensed}
  \copyrightyear{2018}
  \acmYear{2018}
  \acmDOI{XXXXXXX.XXXXXXX}
  \acmConference[Conference acronym 'XX]{Make sure to enter the correct
    conference title from your rights confirmation email}{June 03--05,
    2018}{Woodstock, NY}
  \acmISBN{978-1-4503-XXXX-X/2018/06}
\fi
\makeatother

\begin{document}

\title[Synthetic Reference Audio]{Synthetic Reference Audio: Generated Sound as an Intermediate Step to Real Library Recordings in Film Sound Design}

\author{Christoph Johannes Weber}
\orcid{0009-0001-1643-2591}
\affiliation{%
  \institution{University of Television and Film Munich}
  \institution{LMU Munich}
  \city{Munich}
  \country{Germany}
}
\email{c.weber@hff-muc.de}

\author{Ludwig Degenhardt}
\orcid{0009-0002-4471-1210}
\affiliation{%
  \institution{LMU Munich}
  \city{Munich}
  \country{Germany}
}
\email{ludwig@degenhardt.cat}

\author{Rodolfo Anes Silveira}
\orcid{0000-0003-3846-9579}
\affiliation{%
  \institution{University of Television and Film Munich}
  \city{Munich}
  \country{Germany}
}
\email{research.rodolfo@gmail.com}

\author{Andreas Butz}
\orcid{0000-0002-9007-9888}
\affiliation{%
  \institution{LMU Munich}
  \city{Munich}
  \country{Germany}
}
\email{andreas.butz@ifi.lmu.de}

\author{Sylvia Rothe}
\orcid{0000-0002-3819-3608}
\affiliation{%
  \institution{University of Television and Film Munich}
  \city{Munich}
  \country{Germany}
}
\email{s.rothe@hff-muc.de}

\ifanonpaper\else
  \renewcommand{\shortauthors}{Weber C. J. et al.}
\fi

\begin{abstract}
AI-generated audio has become very feasible in film sound design, but it affects the sound designers' sense of authorship. We interviewed five professionals and built three concepts they envisioned into a Pro Tools plugin. Thirteen professionals then used this in their own environments for a total of almost 24 hours. When the system only marked where sound was needed (spotting), perceived authorship, psychological ownership, expressiveness, and authentic pride did not differ significantly from unaided work. When it supplied the sound (recommendation, generation), authorship, ownership, and pride fell with large effects, and real recordings fared no better than generated sound, but were preferred. We therefore developed synthetic reference audio (SRA), a method that uses generated sound only for retrieving a matching library recording. Four of five participants rated this an improvement and all expected the sound design to remain their own. Our plugin, services, and index are all open source.
\end{abstract}

\ccsdesc[500]{Human-centered computing~Empirical studies in HCI}
\ccsdesc[300]{Human-centered computing~Empirical studies in interaction design}
\ccsdesc[300]{Computing methodologies~Artificial intelligence}

\keywords{Sound Design, Film Post-Production, Creativity Support Tools,
  Generative AI, Human-AI Co-Creation, Video-to-Audio, Audio Retrieval,
  Synthetic Reference Audio, Authorship, Psychological Ownership}

\begin{teaserfigure}
  \includegraphics[width=\textwidth]{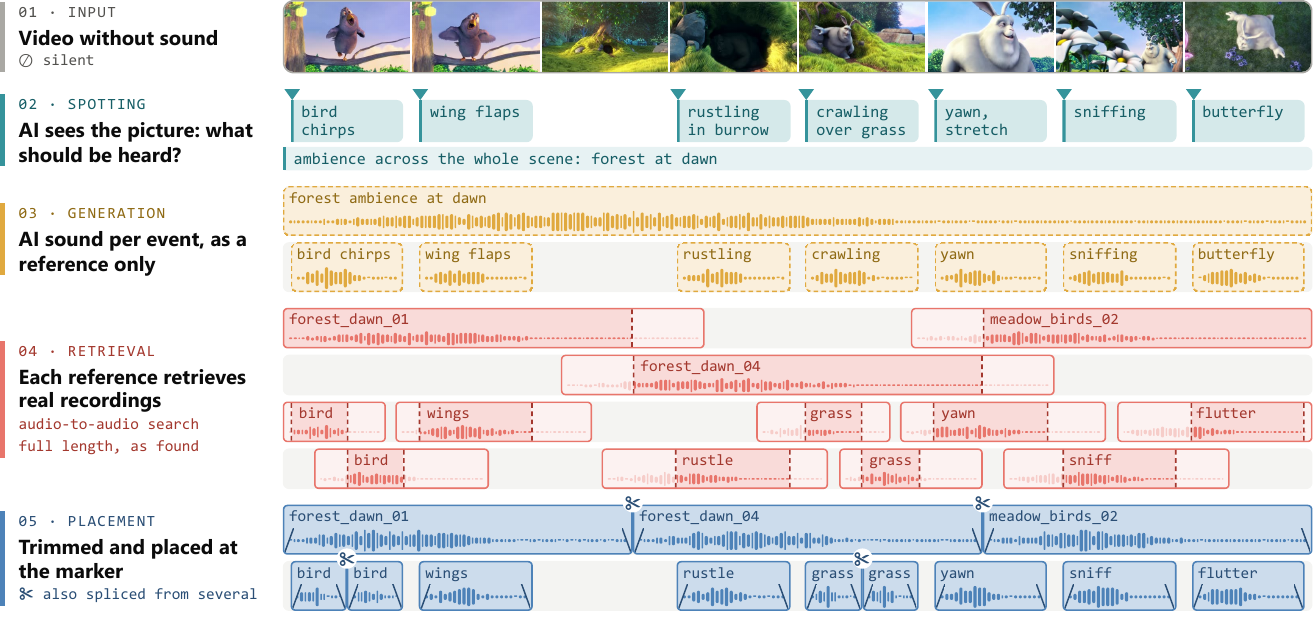}
  \caption{From silent picture to library sound with synthetic reference audio. (1)~The input is video without sound. (2)~Spotting: the system watches the picture and marks what should be heard, one marker per event and an ambience across the scene. (3)~Generation: a model renders one sound per event, used only as a reference. (4)~Retrieval: each reference queries the sound library for the most similar real recordings, audio to audio; they arrive at full length, longer than the event. (5)~Placement: each recording is trimmed to the event (dashed lines in~4) and placed at its marker, spliced from several where needed. Nothing generated reaches the deliverable. Frames from \emph{Big Buck Bunny}~\cite{web:bigbuckbunny}, \textcopyright~2008 Blender Foundation, CC~BY~3.0.}
  \Description{Five horizontal lanes share one timeline. Lane 1, input, in grey: eight frames of an animated film without sound, showing a bird on a branch, a burrow in a forest, a large rabbit waking up, and a butterfly. Lane 2, spotting, in teal: marker flags with shaded ranges for the duration of each event read bird chirps, wing flaps, rustling in burrow, crawling over grass, yawn and stretch, sniffing, and butterfly, with an ambience range across the whole scene, forest at dawn. Lane 3, generation, in amber: dashed clips named after the events, one forest ambience over the full scene and one short clip per event, marked as AI sound used as a reference only. Lane 4, retrieval, in red: the real library recordings at full length, staggered over four tracks because they are longer than the events; on each, the part that will be used is solid and lies exactly under its event, while the overhang before and after is pale behind dashed cut lines. The ambience comes from three recordings and the bird and grass events from two recordings each. Lane 5, placement, in blue: only the used parts remain, trimmed to the events and joined on two tracks with fade-ins, fade-outs and crossfades, scissors marking where pieces were spliced.}
  \label{fig:teaser}
\end{teaserfigure}

\maketitle

\section{Introduction}
\label{sec:introduction}
\begin{loosepar}
Sound design is a central component of film production. It contributes to narrative clarity, shapes atmosphere and emotional engagement, and strongly influences how visual content is perceived~\cite{holman2012sound,murray2019sound,chion2019audio,sider2003if}. It is also a labor-intensive, expertise-dependent practice carried out under substantial time constraints~\cite{holman2012sound,sonnenschein2001sound,yewdall2012practical}, in which designers continuously balance creative judgment with technically demanding and often repetitive tasks.
\end{loosepar}

\begin{loosepar}
Post-production sound work follows a broadly stable sequence \cite{sonnenschein2001sound,holman2012sound}. It begins with \textit{spotting}: reviewing the cut to determine where sound is required. On larger productions this is an explicit, documented pass; on smaller ones it happens implicitly while viewing, and the marking step is skipped. Designers then source or record material, edit and layer it, and balance everything in the mix. Two time- and cost-intensive categories dominate this sourcing and editing work and are the most frequently named targets for automation: \textit{Foley}, the performance and recording of synchronized effects such as footsteps and object handling~\cite{yewdall2012practical,ament2014foley}, and \gls{sfx}, i.e., non-Foley elements drawn from libraries or synthesized~\cite{flueckiger2009sound}. All of this work is assembled in a \gls{daw}, the multitrack software in which sound is edited, layered, and mixed against the picture. \textit{Avid Pro Tools}~\cite{web:protools} is widely regarded as the industry standard~\cite{avanzini2025study,stickland2022professional}.
\end{loosepar}

\begin{loosepar}
Recent advances in \gls{ai} have shown promise for co-creation in the form of \glspl{cst} across several creative domains~\cite{el2024exploration}, including visual arts~\cite{davis2016empirically,ko2023large,oh2018lead}, writing~\cite{calderwood2020novelists,clark2018creative,de2023writing}, and music~\cite{louie2020novice,frid2020music,fu2025exploring,zhang2021cosmic}. By comparison, professional film sound design remains underexplored. The closest study, in sound design, observed nine practitioners using two generative interfaces in open-ended exploration and derived design recommendations from how they worked. The authors called for a study in professional work settings~\cite{kamath2024sound}. Recent generative \gls{v2a} and video-text embedding models now make such support feasible~\cite{cheng2025mmaudio,ni2022expanding,shan2025hunyuanvideo}.
Design guidance for a tool is normally derived from the situation in which the tool was observed. However, exploratory sound-making and deadline-bound production work are different situations. In film post-production, work proceeds against a locked picture, output must meet delivery standards, and the sourcing and editing stages are governed by throughput rather than by curiosity. Such tools therefore have to be studied with professionals, in their own tools and with their own libraries.
The gap we address concerns the result of that work. What a film sound designer delivers is the sound itself, and their credit is attached to it; how different forms of support affect perceived authorship, psychological ownership, expressiveness, and authentic pride in this result has not been measured.
\end{loosepar}

A second gap concerns the form of the output. Current \gls{v2a} models render a clip as one mixed track in which every event and the ambience are summed, whereas a film sound session keeps each element on its own track, so that it can be levelled, replaced, or moved, and delivers separate stems in stereo or multichannel formats. A generated mix would first have to be taken apart; which form generated sound would have to take to enter this pipeline, and whether professionals would adopt it, has not been studied with them.

Accordingly, we address two \glspl{rq}:

\begin{itemize}
\item[(\gls{rq}1)] How do different \gls{ai}-based support concepts for film sound design affect perceived authorship, psychological ownership, expressiveness, and authentic pride in the resulting work? In particular, we ask whether a cost follows the degree of automation, the origin of the supplied material, or the supply of material as such.
\item[(\gls{rq}2)] How can generative audio contribute to film sound design in a form professionals would adopt, and how do they assess such a design?
\end{itemize}

To address these questions, we conducted semi-structured interviews with five professional film sound designers and built three of the support concepts they envisioned into an \gls{aax} plugin for \textit{Avid Pro Tools}: scene-aware sound retrieval, scene-aware audio generation, and spotting guidance that marks where sound is required, the latter implemented as a Wizard-of-Oz component. We then had 13 professional film sound designers work with it in their own Pro Tools environments, both on a short repeated task, unaided and under each form of support, and in extended free use. From these results we derived a fourth mode, synthetic reference audio, in which generated sound only serves to find real recordings. We added it to the plugin, and five of the participants assessed the revised prototype.

We contribute, first, a measurement of where \gls{ai} support comes at a cost to the contribution-related experience in this domain: the cost does not scale with how much the system automates, but splits on whether it supplies material that reaches the deliverable. Recommendation served as the control for the most obvious alternative explanation: it supplied real, professionally recorded material and still cost as much as generation, so the cost is not a response to synthetic sound. Second, the one form of support that carried no measurable cost for our participants: spotting, which does not supply sound as prior systems do, but marks when and where sound is required. Third, two design directions that follow from both and trade against each other: one that keeps generative audio out of the deliverable path entirely and builds only support that structures the work, and one that keeps it as an internal step feeding retrieval from the designer's own archive. Fourth, a method that realises the second direction, \emph{synthetic reference audio} (SRA), and its implementation: the generated sound is an intermediate step, a reference that retrieves a real recording, and never makes it into the deliverable. It responds to what participants required of delivered material: real recordings of production quality with clear provenance, one per event on its own track, not to the authorship result. We built it into the plugin, released the plugin, its backend services, and a prebuilt search index as open source, and report how five of our participants assessed the revised prototype; what it does to authorship is for hands-on use to settle. The pattern is not specific to sound. Generated material can serve as a reference wherever an archive of real material exists. One caveat may limit these contributions. Spotting was a Wizard-of-Oz component with markers made by an expert, whereas recommendation and generation ran on current models, so the conditions differ in maturity as well as in form.

\section{Related Work}
\label{sec:related}
Our questions touch two strands of prior work: how current models can supply Foley and sound effects, and what such support does to the professionals who receive it.

\subsection{Supplying Sound: Generation, Retrieval, and Generation as a Query}
\label{subsec:rw-supply}
Foley and \gls{sfx} can be supplied in two ways: by generating sound from the picture or by retrieving recordings that fit it. Generative \gls{v2a} models synthesize audio conditioned on a video clip, sometimes additionally guided by text prompts. They are of interest to post-production because they could supply candidate Foley and \gls{sfx} layers for further editing.
Research here has converged on a recurring difficulty: encoding both \textit{what} should be heard and \textit{when} it should occur. Successive model families, from closed-set Foley classifiers~\cite{ghose2020autofoley,ghose2022foleygan} via token-based models~\cite{du2023conditional,mei2024foleygen,viertola2025temporally,liu2024tell} to diffusion- and adapter-based systems~\cite{luo2023diff,comunita2024syncfusion,lee2025video,jeong2025read,zhang2026foleycrafter,benita2025cafa}, progressively improved fidelity, open-domain coverage, and temporal control, and the current state of the art trains one high-capacity multimodal generator end-to-end, so that video, text, and audio interact within a single diffusion transformer~\cite{chen2025video}. Two such systems are the backends of our prototype: \textit{MMAudio}~\cite{cheng2025mmaudio}, which adds a dedicated synchronization pathway and reports state-of-the-art quality and synchrony among publicly available \gls{v2a} systems, and \textit{HunyuanVideo-Foley}~\cite{shan2025hunyuanvideo}, which emphasizes scale and audio fidelity and reports particularly strong results on film-oriented benchmarks. In both cases, the generated sound is meant to be used as the result.

Both approaches take one video clip and return one audio track, whereas a scene contains many events, each with its own timing. A line of recent work therefore decomposes the scene before generating. SonicVisionLM uses a vision-language model to name the sound events in a video and then renders each with a text-to-audio model~\cite{xie2024sonicvisionlm}; SEE-2-SOUND renders one spatial track per sound source~\cite{dagli2025see2sound}; LVAS-Agent uses language-model agents to write an audio design document for a long video before generating~\cite{zhang-etal-2025-orchestrating}; FoleyDirector steers generation with a structured temporal script~\cite{li2026foleydirector}; and FoleyDesigner derives a Foley script from a film clip, generates each event, and mixes the result~\cite{li2026foleydesigner}. \citet{hayakawa2026stepbystep} generate a soundtrack track by track, with negative audio guidance keeping each new track free of what the previous ones already contain; SelVA generates only a named source~\cite{lee2026selva} and MMAudioSep separates one from a mix~\cite{takahashi2026mmaudiosep}. Unified models finally generate complete soundtracks, or layered stems alongside the picture itself~\cite{tao2026foleyomni,ning2026soundwich,dahan2026sepgen}.

All of these keep the event structure in the service of generation and deliver generated audio into the result. One by-product points the other way: MMAudio-LABEL reads frame-accurate event labels off the generator itself~\cite{tateishi2026mmaudiolabel}, which makes automated spotting a possible side effect of a \gls{v2a} model. Video understanding offers a second route: temporally grounded models locate events in a video and describe them with timestamps~\cite{krishna2017dense,ren2024timechat}. Our spotting step supplies the same structure, but to retrieval and to the designer's own placement rather than to a generator.

Retrieval supplies the same material from the other end, from recordings that already exist. Video-text embedding models~\cite{sun2019videobert,miech2019howto100m,bain2021frozen,luo2022clip4clip,xu2021videoclip} place video clips and text in a shared space, so a scene segment can be matched against the textual metadata of a sound library. Our recommendation mode builds on \textit{X-CLIP}~\cite{ni2022expanding}, which extends \gls{clip} to video, and inherits the limitation of that route: a recording is only as findable as its description.
Audio-text models such as \gls{clap}~\cite{elizalde2023clap} lift that limit by making a library searchable by sound, and \textit{CLAP-UI} exposes this to sound designers as search by natural language or by a reference recording~\cite{liu2025exploring}.

Searching by sound needs a sound to search with, whether real or generated. Using generated material as a query rather than as a result has precedents outside of sound: HyDE uses a language model to write a hypothetical document and retrieves real documents by its embedding~\cite{gao2023precise}; VisRet renders a text query as an image and retrieves within the image modality~\cite{wu2026visret}; GD-Retriever generates a \enquote{ghost} query for text-to-music retrieval, though directly in a latent space rather than as audio one could hear~\cite{guinot2025gdretriever}. In sound search, the nearest precedent is query by vocal imitation, where the user's own imitation is used as the query~\cite{zhang2020vroom}, and library software already offers search by an example sound to upgrade placeholders~\cite{web:soundly}. A recent benchmark matches synthetic sound effects to the real recordings they were generated from and finds that off-the-shelf audio embeddings do not cross this boundary cleanly~\cite{ash2026doppelganger}.

Matching high-quality sound effects to picture has otherwise been pursued without generation: by joint embeddings that place audio and images in one space~\cite{girdhar2023imagebind,guzhov2022audioclip,wu2022wav2clip}, by contrastive audio-visual models bridged through language~\cite{wilkins2023bridging}, on the argument that generation does not yet produce audio of production-grade quality~\cite{wilkins2025patent}, and by matching library sounds to video through image-text embeddings and placing them on the timeline~\cite{lin2023soundify}. QuAP offers library retrieval and procedural synthesis side by side in one interface and brings the two together at the mixing stage~\cite{garcia2026quap}.

Our approach, SRA, differs in three respects. The query is generated from the picture, not written as text. It is an audible waveform, so embedder and library can be exchanged, rather than a point in one bound embedding space. And it sits in a workflow of spotting, generating per event, and placing the retrieved recording, in which the generated audio never reaches the result, a constraint that follows from what professionals require of delivered material rather than from retrieval accuracy.

\subsection{Creativity Support and Authorship}
\label{subsec:rw-designer}
\label{subsec:CST}
\glsreset{cst}
Whether supplied material helps depends on the person it is supplied to. \Glspl{cst} foster creative processes by supporting exploration, iteration, and the production of new artifacts~\cite{shneiderman2007creativity} and are commonly evaluated with the \gls{csi}~\cite{cherry2014quantifying}; with \gls{ai}, they have extended toward co-creation, from tools that respond to requests to largely autonomous systems~\cite{wu2021ai,deterding2017mixed}. This dimension orders systems by how much they do. What their doing means for the person whose work it is, is a separate question.

The person's side has a vocabulary of its own. Psychological ownership, the feeling that something is \emph{mine}, arises from controlling a target, knowing it intimately, and investing oneself in it~\cite{pierce2003state,van2004psychological}; authentic pride is the feeling that follows from one's own accomplishment~\cite{tracy2009authentic}. All three routes to ownership pass through the work itself, so support that takes over the work can be expected to weaken ownership even where it improves the result.

\begin{loosepar}
For text, this has been confirmed. People who received \gls{ai}-generated text did not feel like its owners yet put their own name to it, and ownership increased with their own influence on the text~\cite{draxler2024ai}; young professionals using ChatGPT felt less accomplished where ownership, challenge, and quality fell together~\cite{kobiella2024machine}. Writers want to keep control where turning ideas into words carries emotional value for them~\cite{biermann2022tool}. Interviews with creative writers found that accepting support depends on what the help is for, on who or what offers it, and on the values the writer holds~\cite{gero2023social}. Steering helps: in music, tools that let novices steer a generative model raised their sense of ownership relative to the \gls{ai}~\cite{louie2020novice}. Credit from others is a separate matter and shifts with whether the \gls{ai} is regarded as a tool or an agent~\cite{epstein2020credit}. Evaluations of co-creative systems with professionals therefore ask whether the result expresses the maker's goals and whether they are proud of it~\cite{yuan2022wordcraft,mirowski2023co}. For sound design these measures have not been taken, although the deliverable differs from text in a way that matters: what a sound designer delivers, and what carries their credit, is the sound itself, so a system that supplies sound supplies part of the deliverable.
\end{loosepar}

Within sound design, the evidence comes from exploratory settings. \citet{kamath2024sound} had nine professionals use two StyleGAN-based interfaces~\cite{karras2020analyzing} on tasks of their own choice and found generative \gls{ai} valued for fast exploration, as an alternative to field recording, and for \enquote{unreal but tangible} palettes. Their five design recommendations all concern the character of the generated sound, its controls, variety, realism, display, and labelling, and they called for a study in professional work settings. Evaluations of \textit{Co-Explorer}~\cite{scurto2021designing} and CLAP-UI found value for search and ideation alongside frustration over limited control, unsatisfactory results, and missing workflow integration. Surveyed game sound practitioners likewise use generative \gls{ai} for ideation rather than production-ready output~\cite{zeng2026generative}, scene-aware tools that propose, place, and generate sounds for video are evaluated with video creators and novices rather than with professionals in their production environments~\cite{yoo2026soundstager,huang2026mosound}, and commercial tools~\cite{web:sonicalchemist,web:krotos,web:reformerpro,web:adobefirefly,web:soundly,web:illugen,web:elevenlabs,web:audiokinetic,web:premiereextend} are already entering professional practice.

Our work follows this call into the setting it left open, professional film sound designers in their own \gls{daw}, and adds the outcome the sound-design literature has not measured: what the support does to the designer's authorship of the result, both for support that supplies material and for support that only structures the work.

\section{Formative Expert Interviews}
\label{sec:expert}
To ground the system concept in professional practice, we conducted five semi-structured interviews with professional film sound designers (\autoref{tab:participants}), asking about current workflows, concrete use cases for \gls{ai} support, prior experience with related tools, and general attitudes toward \gls{ai}. Participants were between 30 and 65 years old with more than five years of professional experience. Interviews were held in German and took 50 to 70 minutes.

The transcripts were coded in \textit{Atlas.ti}~\cite{web:atlasti} by one researcher following Braun and Clarke's approach to thematic analysis~\cite{braun2006using,braun2021one}. Codes and candidate themes were iteratively reviewed and refined throughout the analysis. The full code system is provided in \autoref{app:codes}. Participants are labeled \textit{P1} to \textit{P5}; quotes are translated from German. Three of the five interviewees later also took part in the main study. The interviews informed which three support concepts we built; the interviewees were not involved in implementing them, in designing the task, or in choosing the measures. We report the central comparison both with and without these three participants.

\begin{table}[htb]
  \centering
  \caption{Participants of the formative expert interviews. Experience refers to
    years working professionally in film sound design; age and experience are
    reported as ranges to protect participant anonymity.}
  \label{tab:participants}
  \Description{Four columns and five rows, one per interviewee. The columns are
    participant identifier, age, years of professional experience, and
    professional background. Age and experience are given as ranges: P1
    60 to 65 with 25 to 30 years, P2 50 to 55 with 20 to 25, P3 45 to 50
    with 10 to 15, P4 40 to 45 with 15 to 20, P5 30 to 35 with 5 to 10.
    The backgrounds span feature film, television, documentary,
    advertising, animation, streaming and games, several combined with
    adjacent roles such as Foley artist, production sound recordist or
    mixer.}
  \footnotesize
  \setlength{\tabcolsep}{4pt}
  \renewcommand{\arraystretch}{1.15}
  \begin{tabular}{@{}l r r p{\bgcolwidth}@{}}
    \toprule
    \textbf{ID} & \textbf{Age} & \textbf{Exp.} & \textbf{Professional background} \\
    \midrule
    P1 & 60--65 & 25--30 & Feature films, shorts, documentaries; previously 10 years as theatre sound engineer \\
    P2 & 50--55 & 20--25 & Television and cinema; trained audio engineer; also Foley artist and production sound \\
    P3 & 45--50 & 10--15 & Advertising, television, cinema; sound design and mixing; degree in communications engineering \\
    P4 & 40--45 & 15--20 & Streaming, cinema, animation, advertising, games; Foley, radio drama, production sound \\
    P5 & 30--35 &  5--10 & Film, documentary, advertising; also set recordist and mixer; music production \\
    \bottomrule
  \end{tabular}
\end{table}

\subsection{Envisioned Use Cases}
All five participants saw \gls{ai} as a source of inspiration, particularly for \enquote{non-existing} sounds such as those required in science fiction; \textit{P4} and \textit{P5} extended this to rapid prototyping and low-effort iteration over ideas.
All five also named \gls{ai}-based recommendation from their sound archives, though with differing expectations, from filtering large databases (\textit{P2}, \textit{P3}) to breaking out of habitual search paths (\textit{P4}). \textit{P1} framed it explicitly in terms of whose material is used, preferring retrieval from their own archive over generated material:

\begin{quote}
\textbf{P1:} \textit{\enquote{A tool that helps with sound design [...] by navigating a large sound archive. If you can show the software an image: forest, snow, maybe a bit of wind. And I don't want software-generated ambience, I want the software to know \emph{my} sound archive and make suggestions to me.}}
\end{quote}

Three participants (\textit{P1}, \textit{P2}, \textit{P5}) described a tool that analyzes a scene and generates fitting sounds from scratch, specifically naming Foley because it is time- and cost-intensive: \enquote{a Foley tool would be really great [...] because we often have to work quickly, since there are many films in the pipeline} (\textit{P1}).
Participants further emphasized the time spent on layouting, spotting, and organizational preparation. All five envisioned some form of \gls{ai}-based localization, timestamping, or layouting, in which the tool analyzes the video track to identify sound events and scene changes. As \textit{P3} put it: \enquote{spot everything for me, [...] surface detection [using] image analysis}.

\subsection{Design Expectations and Attitudes Toward AI}
All five participants expected interaction to be grounded in image analysis, and three (\textit{P1}, \textit{P2}, \textit{P5}) also wanted text prompting. A recurring tension concerned granularity of control: four stressed that detailed control is essential, while two added that sometimes \enquote{less is more}: \enquote{just a one-button wonder [...] I would find that strange} (\textit{P3}). Three (\textit{P3}, \textit{P4}, \textit{P5}) emphasized transparency over black-box behavior, and \textit{P4} raised reproducibility across a feature-length film.

All five appreciated recent technical advances for the manual effort they save, and all five also voiced skepticism concerning unpredictable results and whether generative \gls{ai} can meet professional quality standards. Four raised employment concerns, seeing displacement risks less in high-profile creative work than in roles they considered less creative, such as dialogue editing; \textit{P3} additionally raised ethical concerns about training-data provenance.

\subsection{Where Participants Drew the Line}
\label{subsec:predicted-boundary}
When describing which support they would accept, participants primarily made a distinction between work they considered creative and work they did not, alongside two further conditions: that the outcome be clearly defined and verifiable, and that they retain control over it. All five were willing to delegate repetitive or less creative tasks. For creative steps, all five insisted on the final say: \enquote{I wouldn't want to hand over the task of picking the details myself, the ones that are creatively and content-wise interesting} (\textit{P5}). Two tied this to authorship more directly, pointing to the ethical sourcing of training material and the way black-box behavior blurs creative accountability: if a library someone worked to build is fed into a model, \enquote{no one can really tell, because it's such a black box} (\textit{P3}).
Across the interviews, participants framed support as most promising where it remained controllable, bounded, and directed at preparatory or less creative tasks: \gls{ai} should enhance existing processes without replacing creative decision-making.

\section{System}
\label{sec:concept}
The interviews point to three capabilities that recur across participants and can be grounded in current models: scene-aware audio generation for Foley and \gls{sfx}, scene-aware sound recommendation from an archive, and spotting support through timestamping and placement guidance. They also constrain how such support should behave: visually grounded interaction with optional textual steering, fine-grained and labeled controls, reproducible behavior, outputs compatible with professional post-production, low enough latency for iterative use, and integration into existing working processes rather than their replacement. We built all three into a plugin\anonvariant{\footnote{GitHub link omitted for anonymous review.}}{\footnote{\url{https://github.com/ai-sound-design}}} for \textit{Avid Pro Tools}, the industry-standard \gls{daw} in film post-production~\cite{avanzini2025study,stickland2022professional}, so that support sits in the environment professionals actually work in and results land directly in their editing timeline.

\begin{figure}[htb]
  \centering
  \figbox{\figcol}{%
    \includegraphics[width=\figcol]{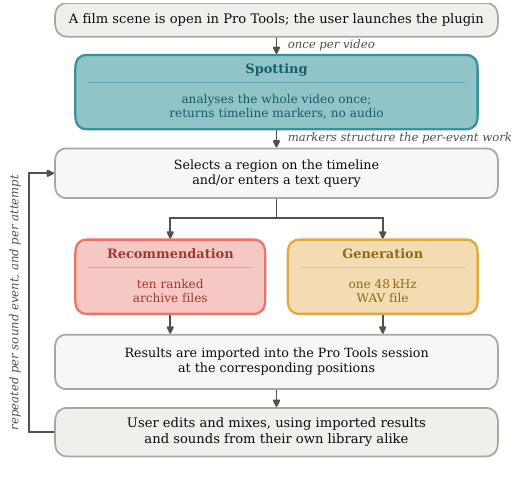}
  \caption{Interaction flow of the integrated tool. Spotting runs once per video and returns markers, no audio; recommendation and generation are re-entered per sound event. In the study, each condition exposed a single feature; the spotting analysis is a Wizard-of-Oz simulation.}
  \label{fig:user-journey}
  \Description{A flowchart of seven stages, top to bottom, for one pass through the
    plugin. It starts with the scene open and the plugin launched,
    passes through spotting, then narrows to a single stage where the
    user selects a timeline region or types a query. From there it
    branches into two boxes, recommendation returning ten ranked archive
    files and generation returning one 48 kHz WAV file based on the
    selected video part, which rejoin for import at the marked positions
    and for editing and mixing. An arrow up the left side closes the
    loop back to the query stage.}
  }
\end{figure}

\begin{figure*}[htb]
  \centering
  \figbox{\figfull}{%
  \begin{minipage}[c]{0.45\figfull}
    \centering
    \begin{subfigure}{\linewidth}
      \centering
      \includegraphics[width=\linewidth]{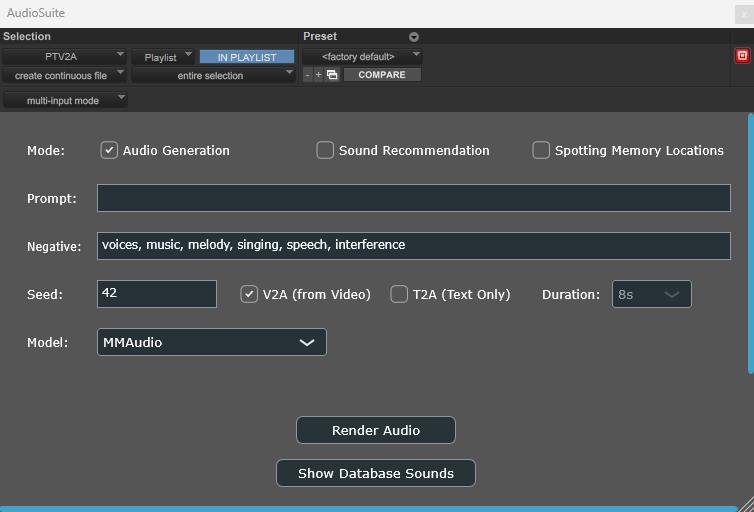}
      \caption{Generation mode: prompt, negative prompt, seed, model backend, and \gls{v2a}/\gls{t2a} toggle.}
      \label{fig:audiogenerationUI}
    \end{subfigure}
  \end{minipage}
  \hfill
  \begin{minipage}[c]{0.52\figfull}
    \centering
    \begin{subfigure}{\linewidth}
      \centering
      \includegraphics[width=\linewidth]{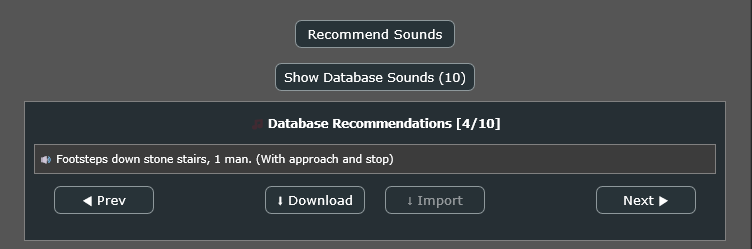}
      \caption{Recommendation results, with navigation and explicit download and import actions.}
      \label{fig:soundrecommendationUI}
    \end{subfigure}\par\medskip
    \begin{subfigure}{\linewidth}
      \centering
      \anonvariant{\includegraphics[width=\linewidth]{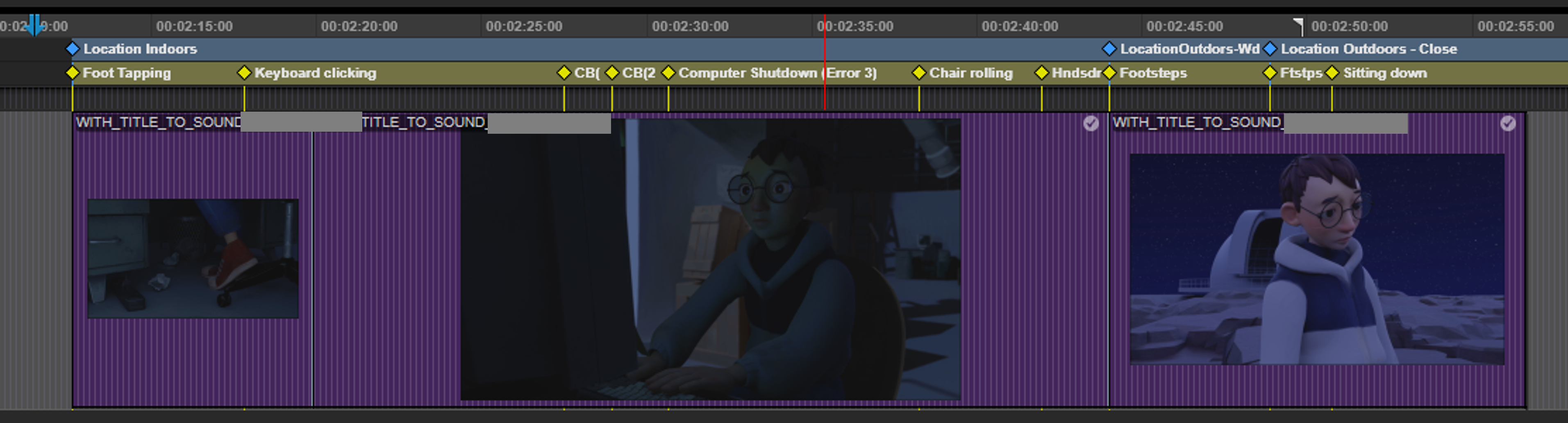}}%
                  {\includegraphics[width=\linewidth]{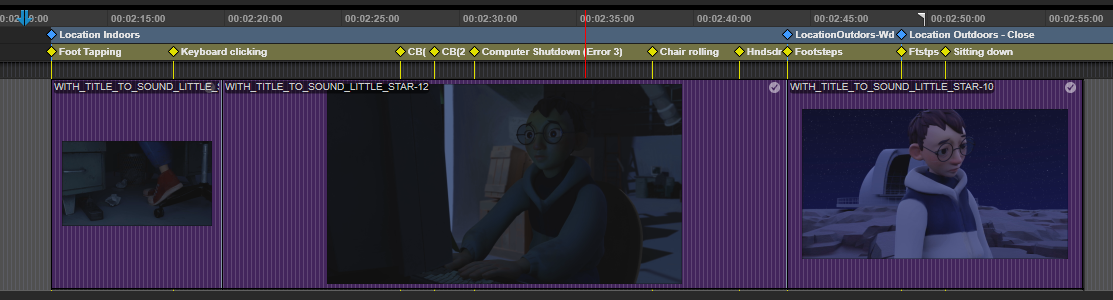}}
      \caption{Spotting result: inserted markers as placement guidance for subsequent editing.}
      \label{fig:spottingsupportUI}
    \end{subfigure}
  \end{minipage}
  \caption{The three plugin modes. Each follows the same pattern: the user configures inputs, triggers processing, and receives the result directly in the Pro Tools session.}
  \label{fig:ui}
  \Description{Three screenshots of the plugin inside Pro Tools, one per mode. (a)
    Generation: mode checkboxes, a prompt and a negative prompt field, a
    seed, a video-to-audio or text-only choice, a duration, a model
    menu, and buttons to render audio and to show database sounds. (b)
    Recommendation: one result of ten with its archive description, and
    buttons to step through the results, download and import, with
    import inactive until the file is downloaded. (c) A timeline where
    the returned markers from spotting name the events, among them foot
    tapping and chair rolling, above three video clips.}
  }
\end{figure*}

Used together, the three modes form one pass over a scene (Figure~\ref{fig:user-journey}): spotting runs once per video and structures the session with markers; recommendation and generation are then entered per sound event, and their results are imported at the marked positions, where they are edited and mixed alongside material from the designer's own library. The guided comparison, by contrast, exposed exactly one feature per condition. For generation and recommendation, the primary interaction unit is a user-selected scene segment, which aimed to preserve user agency while giving the system explicit visual context; users can optionally add textual guidance or use text-only prompts. The interface exposes labeled controls and displays the request context (prompt, seed, model choice) for reproducibility.

\subsection{Audio Generation}
The main design decision concerned model selection. We screened 16 candidate \gls{v2a} models~\cite{cheng2025mmaudio,shan2025hunyuanvideo,ghose2022foleygan,ghose2020autofoley,du2023conditional,mei2024foleygen,lee2025video,chen2025video,xing2024seeing,liu2024tell,viertola2025temporally,jeong2025read,luo2023diff,wang2024frieren,benita2025cafa,zhang2026foleycrafter}, excluding those without public inference code, released weights, or disclosed training data, those restricted to a fixed set of sound classes, and those whose audio specifications rule out professional post-production. Of the three remaining candidates we integrated two with complementary strengths as alternative backends (\autoref{fig:audiogenerationUI}), each in one of its released checkpoints, i.e., sets of trained weights: MMAudio~\cite{cheng2025mmaudio} (\texttt{large\_44k\_v2}), which performs strongly on VGGSound-Test~\cite{chen2020vggsound}, is more efficient at inference, and supports the optional text-only path, \acrfull{t2a}, of our interaction design; and HunyuanVideo-Foley~\cite{shan2025hunyuanvideo} (\texttt{xxl}), which reports stronger results on the film-oriented MovieGen-Audio-Bench~\cite{polyak2024movie} and generates natively at 48\,kHz. Default inference parameters are listed in \autoref{app:params}.

\subsection{Sound Recommendation}
Retrieval is embedding-based: the selected video segment is encoded with X-CLIP~\cite{ni2022expanding}, chosen because our interaction design requires video-only, text-only, and hybrid queries within a single embedding space, and compared by cosine similarity against precomputed library embeddings, returning a ranked Top-$K$ list ($K=10$) with similarity scores and metadata (Figure~\ref{fig:soundrecommendationUI}); when video and text are combined, a weighted fusion forms a single query embedding. The library side is represented textually (each item is embedded as \texttt{category + ": " + description}), so retrieval depends on metadata quality and does not support content-based audio similarity.

Ideally the system would operate on the user's own archive, but robust ingestion and indexing of arbitrary personal libraries was out of scope, and per-participant libraries would also have made retrieval results neither comparable across participants nor reproducible. We therefore used a fixed subset of the \textit{BBC Sound Effects Archive}~\cite{web:bbcsfx} (3{,}980 indexed items), available for research use~\cite{web:bbcsfxlicense}, excluding files longer than 30 seconds to match the short-clip retrieval scenario.

\subsection{Spotting Support}
Spotting is included in the study to investigate the interaction and workflow value of marker-based guidance for identifying sound events and scene transitions. Unlike generation and retrieval, which respond to arbitrary segment selections and free-text prompts, spotting operates on a fixed video and takes no input beyond the user's request. For a given video, a real spotting system should therefore ideally produce the same set of temporally grounded markers on each run. This makes a predefined output sufficient to represent the system behavior relevant to the study, whereas generation and retrieval require dynamic outputs that depend on the user's input. Analysing the scene live in every study session would also have taken far longer than generating or retrieving a sound for a selected segment.

In the study version, spotting is therefore a Wizard-of-Oz component. Upon request, the plugin enters a simulated analysis state for 11 seconds, displaying staged progress messages before inserting a predefined set of memory-location markers (Figure~\ref{fig:spottingsupportUI}). The markers were derived from an actual production spotting pass conducted by one of the authors, a professional film sound designer, providing an expert-produced reference output: an upper bound on the quality of spotting guidance considered in the study, rather than a claim about the capabilities of current automated systems.

\subsection{Hybrid Mode: Synthetic Reference Audio}
\label{subsec:sra}
\begin{figure*}[htb]
  \centering
  \figbox{\figfull}{%
  \setlength{\sraH}{0.37\figfull}%
  \begin{minipage}[t]{0.69\figfull}
    \centering
    \begin{subfigure}[t]{\linewidth}
      \centering
      \includegraphics[height=\sraH]{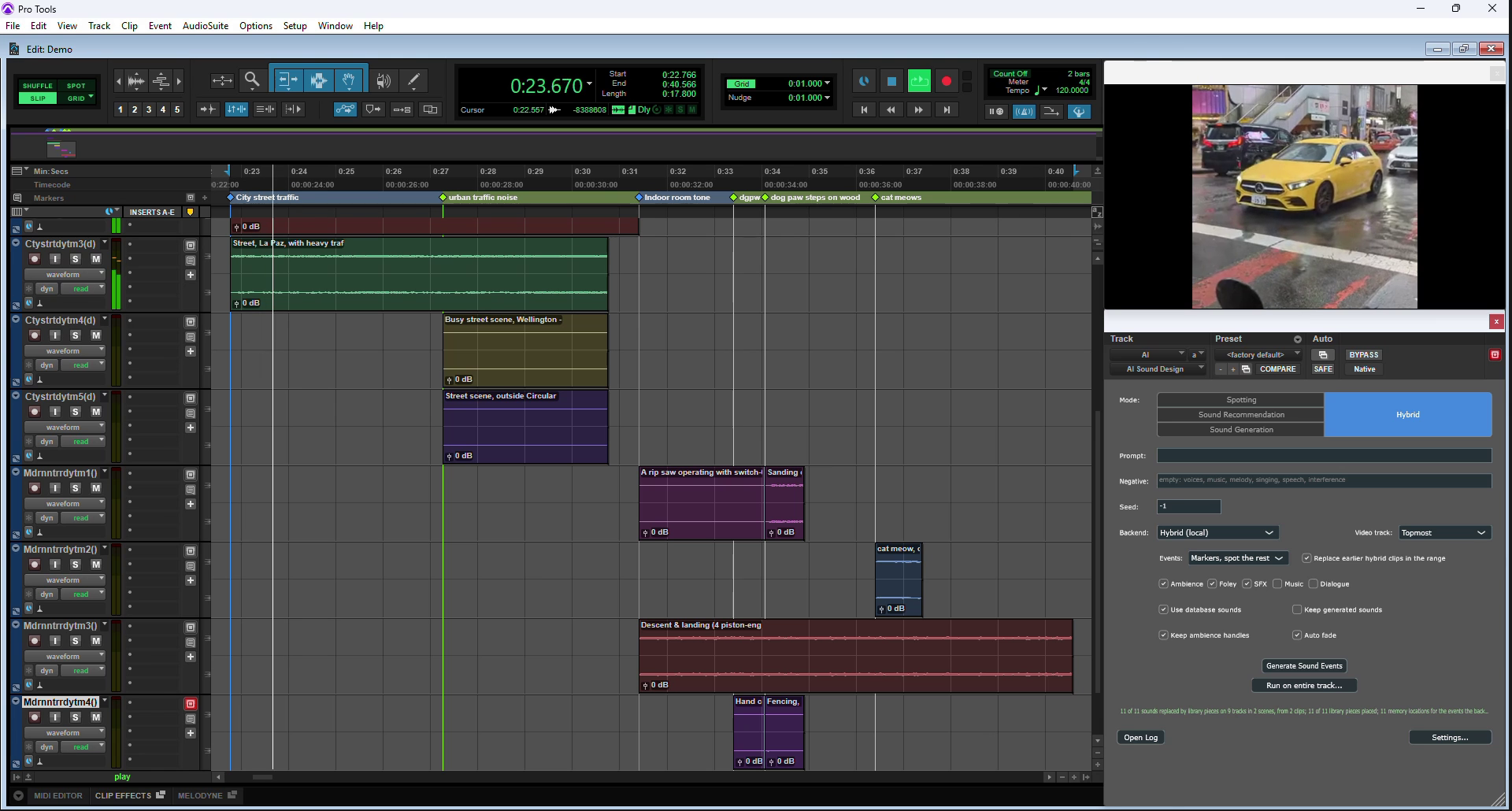}
      \caption{One hybrid run on a two-scene demo clip, as it lands in Pro Tools: the markers from spotting above the timeline, one library recording per event on its own track, and the panel with the options and the run summary.}
      \label{fig:sra-run}
    \end{subfigure}
  \end{minipage}
  \hfill
  \begin{minipage}[t]{0.265\figfull}
    \centering
    \begin{subfigure}[t]{\linewidth}
      \centering
      \begin{tikzpicture}
        \node[anchor=south west, inner sep=0] (img) {\includegraphics[height=\sraH]{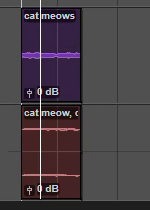}};
        \begin{scope}[x={(img.south east)}, y={(img.north west)}]
          \draw[sraarrow] (0.50,0.743) to[out=0, in=0, looseness=1.1] (0.50,0.274);
        \end{scope}
      \end{tikzpicture}
      \caption{Same run with \enquote{Keep generated sounds}, one event: the generated reference (upper clip) and, below it, the recording retrieved with it.}
      \label{fig:sra-pairs}
    \end{subfigure}
  \end{minipage}
  \caption{The hybrid mode built after the study: spotting, one generated candidate per event, retrieval queried by that candidate, and placement of the retrieved recording with handles and fades. The generated audio serves only as the reference for the search (synthetic reference audio, SRA) and stays off the timeline unless the designer keeps it for comparison, as in~(b), where the arrow runs from the reference to the recording it retrieved.}
  \label{fig:sra}
  \Description{Two screenshots of Pro Tools with the plugin. (a) The whole
    window after a hybrid run: a marker lane above the timeline names the
    detected events; below it nine audio tracks each hold one library
    recording per event; the plugin panel on the right shows the hybrid
    options and a summary line. (b) A cut-out of the timeline from a run
    with the generated sounds kept, showing one event: the short-named
    generated clip \enquote{cat meows} above and the library recording
    \enquote{cat meow} with its archive description below, both at 0~dB,
    with a curved red arrow from the upper to the lower clip.}
  }
\end{figure*}
After the study, we added a fourth mode that composes the three concepts into one pass over a selected range of the timeline (Figures~\ref{fig:teaser} and~\ref{fig:sra}). Spotting is implemented in this mode: a locally run vision-language model (Gemma~4~\cite{gemma2026technical}) is shown timecoded frames from the video in overlapping batches and returns the sound events they imply, each with a category (dialogue, Foley, \gls{sfx}, ambience, or music), a short description, and start and end times. Foley and \gls{sfx} events are split at picture cuts, whereas ambiences run across them; the designer can also pass existing markers instead. For each event, one of the generation backends renders a candidate from the event's segment of the video, with the description as the prompt.
With \emph{Use database sounds}, this candidate does not go to the timeline; it becomes the query. The library, which can be the BBC archive or folders of the designer's own recordings, is indexed by sound: every recording is cut into short overlapping windows, each embedded with \gls{clap}~\cite{elizalde2023clap}, so a match returns not only a file but the position in it at which the sound occurs. The event's description first proposes recordings by text, as the recommendation mode did, and the search by sound then selects the stretch most similar to the candidate. If no recording is similar enough, the generated sound stays in place as a placeholder. The plugin places the retrieved recording on one track per event at the marked position, trimmed to the event and with fades applied; ambiences keep handles before and after the event for the fades (Figure~\ref{fig:sra-run}). The generated audio thus serves only as the reference by which the real recording is found, which is why we call it synthetic reference audio. It reaches the session only if the designer ticks \emph{Keep generated sounds}, which places each reference above the recording it retrieved, for comparison (Figure~\ref{fig:sra-pairs}). Compared with the recommendation mode of the study, retrieval no longer depends on the library's metadata; compared with the generation mode, nothing generated is delivered, so the output quality and the training-data provenance of the generative model are only relevant to the query, not to the deliverable.

\subsection{Implementation}
The prototype follows a client--server architecture. The client is a native \gls{aax} plugin built with JUCE~\cite{web:juce}, a C++ framework for audio applications and plugins, and interfaces with Pro Tools through \gls{ptsl}~\cite{web:ptsl}. It reads the current timeline selection and timecodes, resolves the corresponding video clip, imports returned audio at specified timeline positions, and creates markers. Backend inference and retrieval run on a local \gls{gpu} workstation, keeping both components within the experimental setup and avoiding third-party \glspl{api}. Generation returns a Pro Tools-compatible WAV file in 24-bit \gls{pcm} at 48\,kHz. Video inputs were restricted to segments of 4--12 seconds, matching the short-clip regime supported by both generation models.

A practical deployment constraint applies to in-situ studies of professional \gls{daw} workflows: standard Pro Tools installations do not load unsigned \gls{aax} plugins. We therefore used PACE-signed builds~\cite{web:pace} (builds carrying the digital signature of PACE Anti-Piracy that Avid requires of third-party plugins) for Windows and macOS to enable the prototype to run within Pro Tools under realistic workflow conditions.
%
The plugin, the backend services, a browser interface to the same modes, and an installer are available as open source on the project page. The search index is published separately, prebuilt for the complete BBC Sound Effects Archive of about 33{,}000 recordings, so the search runs without downloading or embedding the archive.\anonvariant{\footnote{Hugging Face link omitted for anonymous review.}}{\footnote{\url{https://huggingface.co/datasets/ai-sound-design/bbc-sound-index}}} It holds the metadata, the text embeddings of the descriptions, and the \gls{clap} embeddings of two-second windows that start every second, stored as 8-bit integers, which keeps it at about 2.5\,GB. It contains no audio; a recording is only fetched from the BBC when it is previewed or placed.

\section{User Study}
\label{sec:study}

\subsection{Study Design}
We conducted a remote, self-guided, two-part study orchestrated through a single online questionnaire implemented in SoSciSurvey~\cite{web:sosci}. This format allowed participants to work in their own Pro Tools environments while enabling recruitment from the target population of film professionals. The professionals we sought are spread across Germany and have little spare time; working remotely, each could take part at a time of their choosing. Participants booked individual four-hour time slots, which kept backend access to one participant at a time and let us provide technical support where necessary. Data collection relied on questionnaire measures: repeated short scales after each guided condition and a final set of questionnaires and open-ended questions after free testing. We used a uniform 11-point agreement scale (0 = strongly disagree, 10 = strongly agree) across all Likert-type items for consistency across measures. Although this differs from the native five-point \gls{sus} and seven-point \gls{tam} formats, prior work suggests that five-, seven-, and eleven-point response scales yield practically equivalent scores on standardized usability measures~\cite{lewis2021measuring}. Finer-grained response scales may additionally reduce response interpolation in unsupervised electronic administration~\cite{finstad2010response}. The questionnaire was offered in German and English, with standardized instruments translated from their published items for the German version; all participants in the final sample completed it in German. Item wordings for all adapted and self-developed measures are provided in English in \autoref{app:questionnaire-items}.

In Part 1 (\enquote{Guided Study Part}), addressing \gls{rq}1, participants completed the same short sound-design task, adding Foley and \gls{sfx} to a provided silent scene, four times using the same Pro Tools example session, in four conditions: a baseline without support (B0), sound recommendation only (T1), audio generation only (T2), and spotting support (T3).

We used a within-subject design with a counterbalanced Latin square~\cite{williams1949experimental} to mitigate ordering effects. Participants were assigned to one of four condition sequences via personalized survey links, with sequence cells refilled when dropouts became apparent during data collection. The four sequences were represented by 3, 4, 3, and 3 participants, providing the closest possible allocation for $N=13$. Therefore, condition positions were approximately balanced by design; however, the small number of participants per sequence precluded a meaningful statistical test of sequence effects.
In all four conditions participants worked in their own Pro Tools environment and were free to draw on their own sound libraries; the material offered by the recommendation condition came from the fixed \textit{BBC Sound Effects Archive} subset instead, so what varied across conditions was whether the system supplied material, not whether the designer had material available. Each condition allowed up to 10 minutes, a deliberately brief first encounter that keeps the four conditions comparable within a study of about 1.8 hours. After each condition, participants were instructed to reopen an unchanged copy of the Pro Tools session to minimize carry-over effects.

Part 2 (\enquote{Free Testing Study Part}) complemented the controlled comparison with an open-ended evaluation of the prototype as a \gls{cst}. It served two purposes: to show whether professionals would adopt material-supplying support at all, which decides whether the cost measured in Part~1 matters in practice, and to collect what they would require of it, which informed the design addressed in \gls{rq}2. Participants tested the system freely for at least 30 minutes, preferably in their own sessions and projects. Due to the Wizard-of-Oz implementation of spotting, free testing covered only recommendation and generation. Participants were informed at the start of this part that spotting was simulated and would not analyse their own material. As all spotting measures had been collected beforehand, this disclosure could not affect the guided ratings.
As the questionnaire orchestrated the entire procedure, recorded page times included hands-on work in Pro Tools. Study duration averaged about 1.8 hours (M = 106.5 minutes; SD = 32.6; median (Mdn) = 105; range = 62--156) based on SoSciSurvey's outlier-trimmed page-time measure, substantially exceeding the required 30-minute free-testing minimum.

\subsection{Recruiting and Study Material}
We recruited primarily through individualized email invitations sent to approximately 330 members of the \textit{Bundesverband Filmton}, the German professional association for film sound~\cite{web:bvft}. Additional recruitment used social media, professional contacts of one of the authors with a background in film sound design, and calls on professional forums. Participants were therefore predominantly, though not exclusively, based in Germany. The invitation explicitly encouraged participation from practitioners sceptical of or concerned about \gls{ai}, to counter self-selection toward \gls{ai} enthusiasts. Eligibility required several years of professional experience in sound design and Avid Pro Tools (2024.x or newer). Participants received the example session, plugin installers, and a personalized questionnaire link by email, and were compensated with 40 Euros. Data collection ran from late January to early March 2026.

The example session for the guided part featured a 44-second animated clip set in and around an observatory at night. The clip was selected for sound-design opportunities relevant to the support conditions: discrete Foley events (foot tapping, keyboard use, a computer error, and rolling back in a chair), a scene transition, and an ambience change as the character walks outside. The clip is short but dense: in the film's original sound design, these 44 seconds hold about 100 clips cut from about 30 recordings, music not counted.

\subsection{Measures and Questionnaires}
\label{subsubsec:questionnaires}

\paragraph{Guided Study Part Measures:}
After each condition, participants completed a post-task set of three items per construct, each adapted to refer to the sound design just produced: \textbf{perceived authorship} from the authorship and ownership operationalisation of \citet{draxler2024ai}, \textbf{psychological ownership} from the scale of \citet{van2004psychological}, \textbf{expressiveness} combining two \gls{csi} items~\cite{cherry2014quantifying} with an item on expressing one's creative goals adopted from prior evaluations of co-creative systems~\cite{yuan2022wordcraft,mirowski2023co}, and \textbf{authentic pride} combining a pride-in-the-outcome item from the same evaluations~\cite{yuan2022wordcraft,mirowski2023co} with two self-developed items informed by \citet{tracy2009authentic}. As the four turn out to be strongly intercorrelated, we read them as facets of one contribution-related experience rather than as independent outcomes.

\paragraph{Free Testing Study Part Measures:}
After free testing, participants completed the \gls{csi}~\cite{cherry2014quantifying} (its two collaboration items are inapplicable to the prototype and therefore not rated), three items each for \textit{\gls{pu}} and \textit{\gls{peou}} adapted from \gls{tam}~\cite{davis1989technology}, three custom items on willingness to use the support professionally, and the \gls{sus}~\cite{brooke1996sus}. Finally, three open-ended questions asked about helpful and bothersome situations, requirements for professional adoption, and suggested improvements.

\subsection{Demographics}
\label{subsec:demographics}
In total, 37 professional film sound designers participated. We excluded 13 submissions due to incomplete questionnaires, 8 because participants relied solely on the example videos rather than using the plugin hands-on (identified through backend usage checks and, later in recruitment, a self-report item), and 3 because they did not use the prototype's full functionality, yielding a final sample of N = 13. All included participants identified as male, aged 25 to 65 years (M = 43.62, SD = 11.98), with on average 13.77 years (SD = 9.78) of working experience as sound designers in film production and 10.62 years (SD = 13.27) in other sound design areas. Three of them had also taken part in the formative expert interviews (\autoref{sec:expert}); excluding them leaves the results on authorship, ownership, and pride in place, and their ratings of the two material-supplying conditions were close to those of the remaining ten, so the central comparison does not appear to be driven by previously interviewed participants.

\subsection{Follow-up Survey on the Revised Prototype}
\label{subsec:followup-method}
Eight months after the study, we invited all its participants to a short, voluntary online survey on the revised prototype. The survey was not compensated. It showed four screen-recorded demonstrations of about three minutes in total, one per revised function (spotting, recommendation, generation) and one of the hybrid mode (Section~\ref{subsec:sra}); respondents could not use the software themselves. After each demonstration, two items in the study's 0--10 format asked how the function compared with the version used in the study (0 = clearly worse, 5 = unchanged, 10 = clearly better) and whether the respondent could imagine using it in a real project. The hybrid mode had three further items: whether one track per sound event matters, whether it matters that the delivered sounds are library recordings rather than generated ones, and whether the sound design would still remain their own when working on from this result. An open question asked what would still keep them from using the revised prototype in their everyday work (\autoref{app:questionnaire-items}). Age range and years in film sound were collected to match responses to the study sample. Five of the 13 participants in the analysed sample responded. Each of them had worked hands-on with the earlier version in their own Pro Tools environment, so the recordings showed them changes to a tool they knew, in their professional working environment. The responses indicate how the revision was received, not whether it works in practice.

\section{Results}
\label{sec:results}
All construct scores use the 0--10 response scale. Analyses of the final sample of $N=13$ were computed in \textit{SPSS}~\cite{web:spss}.

\subsection{Guided Study Part}
We computed condition-specific composites by averaging items after reverse-coding. Within conditions, Cronbach's $\alpha$ ranged from .56 to .84 for perceived authorship, .80 to .96 for psychological ownership, .67 to .98 for expressiveness, and .93 to .97 for authentic pride. Treating the composites as approximately interval~\cite{norman2010likert}, we used \gls{ra} as the omnibus test~\cite{muhammad2023guidelines}. Mauchly's test was non-significant for all four constructs, but for expressiveness it was borderline ($p=.054$) with the lowest sphericity estimate ($\varepsilon=.62$), so we report the Greenhouse--Geisser corrected result there as the conservative choice; Friedman tests as non-parametric robustness checks agreed with every omnibus result. We followed each omnibus test with all six pairwise contrasts per construct, using paired $t$-tests with Holm correction (\autoref{tab:posthoc}). A sensitivity analysis shows the design resolves $|d_z| \geq 0.85$ with 80\% power at $N=13$; significance requires $|d_z| \geq 0.60$ uncorrected and $|d_z| \geq 0.87$ at the strictest Holm step.

All four omnibus tests were significant with large effects: perceived authorship $F(3,36)=16.43$, $p<.001$, $\eta_p^2=.578$; psychological ownership $F=15.63$, $p<.001$, $\eta_p^2=.566$; expressiveness $F(1.84, 22.13)=6.20$, Greenhouse--Geisser corrected $p=.008$, $\eta_p^2=.341$; authentic pride $F=26.48$, $p<.001$, $\eta_p^2=.688$. The full per-condition descriptives are provided in \autoref{app:descriptives}.

\begin{figure*}[htb]
  \centering
  \figbox{\figfull}{%
  \includegraphics[width=\figfull]{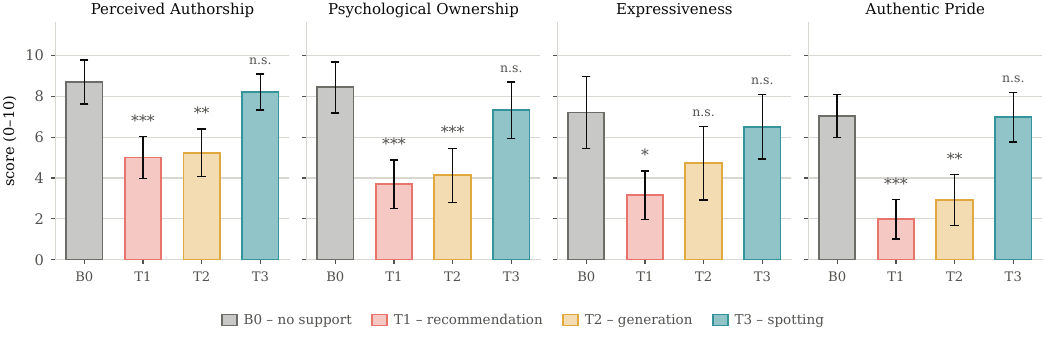}
  \caption{Condition means per construct with Cousineau--Morey normalised 95\% confidence intervals (the interval matching a within-subject design). Colour encodes the system's role: grey for the unsupported baseline, warm hues for the two conditions in which the system supplies audio material, teal for spotting, where it supplies none. Asterisks mark Holm-corrected contrasts against the baseline B0 ($^{*}p<.05$, $^{**}p<.01$, $^{***}p<.001$).}
  \label{fig:guided}
  \Description{Four bar charts, one per construct, comparing the four conditions on
    a zero-to-ten scale. In all four panels the baseline and spotting
    stand high while recommendation and generation sit three to five
    points lower. Means in condition order B0, T1, T2, T3: authorship
    8.69, 5.00, 5.23, 8.21; ownership 8.44, 3.69, 4.13, 7.31;
    expressiveness 7.21, 3.15, 4.72, 6.51; pride 7.03, 1.97, 2.92, 6.97.}
  }
\end{figure*}

The contrasts show a two-group structure rather than a graded ordering (\autoref{fig:guided}). \textbf{Spotting support (T3) did not differ significantly from the baseline on any of the four constructs} (all $p_{\text{Holm}} \geq .418$), and the corresponding effect sizes were negligible ($|d_z| \leq 0.36$). Both sound recommendation (T1) and audio generation (T2) fell significantly below the baseline on perceived authorship, psychological ownership, and authentic pride, with large effects ($|d_z|$ from 1.30 to 1.95). On expressiveness only T1 differed significantly from the baseline ($p=.016$); T2 did not ($p=.252$).

\textbf{T1 and T2 did not differ significantly on any construct} (all $p_{\text{Holm}} \geq .107$). Spotting support was rated significantly higher than T1 and T2 on authorship, ownership, and pride, and significantly higher than T1 on expressiveness.

\paragraph{Robustness.}
The four constructs were moderately to strongly intercorrelated ($r$ = .38 to .77), so they should be read as overlapping facets of contribution-related experience rather than as independent outcomes. Within participants, across the four conditions, they moved together even more closely (repeated-measures $r$ = .61 to .88). A summary index, the mean of all twelve items per condition ($\alpha$ from .83 to .94 within conditions), showed the same pattern ($\eta_p^2=.648$; T3 against the baseline $\Delta=-0.59$, 95\% confidence interval (CI) [$-1.76$, $+0.58$]). One participant scored at the scale maximum on 15 of 16 composites but consistently responded in the opposite direction to all reverse-worded items, providing evidence against inattentive responding. Excluding this case strengthened every omnibus effect ($\eta_p^2$ = .626, .613, .426, .745) and left the non-significance of all T3--baseline contrasts unchanged, so we retain the full sample. Three participants had also taken part in the formative interviews (Section~\ref{subsec:demographics}). Excluding them ($N=10$) left the pattern intact: the effects on authorship, ownership, and pride were of similar size ($\eta_p^2$ = .618, .626, .676), both T1 and T2 remained significantly below the baseline on all three (all $p_{\text{Holm}} \leq .018$), T3 still did not differ significantly from the baseline on any construct (all $p_{\text{Holm}} \geq .523$, $|d_z| \leq 0.23$), and T1 and T2 did not differ significantly from each other (all $p_{\text{Holm}} \geq .096$). Only expressiveness, already the weakest effect, lost significance in the reduced sample (Greenhouse--Geisser corrected $F(1.71, 15.36)=3.58$, $p=.059$, $\eta_p^2=.285$). Descriptively, the three interviewees rated their unaided work higher than the remaining ten and the two material-supplying conditions at a similar level, so their losses were, if anything, larger. Under spotting their mean lay about 2.5 points below their own baseline, whereas the mean of the remaining ten was level (summary index for baseline, T1, T2, and T3: 9.56, 3.61, 3.86, and 7.03 for the interviewees; 7.33, 3.41, 4.37, and 7.32 for the remaining ten). With three people, this is a description, not a test.

\begin{table}[t]
  \centering
  \caption{Post-hoc contrasts for the guided study part, $N=13$. Paired $t$-tests
    with Holm-corrected $p$ values; $\Delta$ is the mean difference on the 0--10
    scale with its uncorrected 95\% confidence interval (CI), $d_z$ the within-subject effect size. T3 does not differ
    significantly from the baseline on any construct, while both T1 and T2 fall
    significantly below the baseline on authorship, ownership, and pride.}
  \label{tab:posthoc}
  \Description{Five columns and 24 rows, in four blocks of six by construct. The
    columns are the contrast, the mean difference, its confidence
    interval, the effect size, and the corrected p value. Each block
    holds the same six pairwise contrasts among the four conditions.
    Differences against the baseline range from minus 0.05 to minus
    5.05, spotting against the two material-supplying conditions from
    plus 1.79 to plus 5.00, and generation against recommendation from
    plus 0.23 to plus 1.56.}
  \footnotesize
  \setlength{\tabcolsep}{4pt}
  \renewcommand{\arraystretch}{1.05}
  \begin{tabular}{@{}l r@{\hspace{3pt}}l r r@{}}
    \toprule
    \textbf{Contrast} & \textbf{$\Delta$} & \textbf{95\% CI} & \textbf{$d_z$} & \textbf{$p_{\text{Holm}}$} \\
    \midrule
    \multicolumn{5}{@{}l}{\textit{Perceived authorship}} \\
    T1 $-$ B0 & $-3.69$ & [$-5.10$, $-2.28$] & $-1.58$ & $<.001$ \\
    T2 $-$ B0 & $-3.46$ & [$-5.07$, $-1.85$] & $-1.30$ & .002 \\
    T3 $-$ B0 & $-0.49$ & [$-1.94$, $+0.97$] & $-0.20$ & .959 \\
    T2 $-$ T1 & $+0.23$ & [$-1.45$, $+1.91$] & $+0.08$ & .959 \\
    T3 $-$ T1 & $+3.21$ & [$+1.94$, $+4.47$] & $+1.53$ & $<.001$ \\
    T3 $-$ T2 & $+2.97$ & [$+1.60$, $+4.35$] & $+1.31$ & .002 \\
    \addlinespace[2pt]
    \multicolumn{5}{@{}l}{\textit{Psychological ownership}} \\
    T1 $-$ B0 & $-4.74$ & [$-6.46$, $-3.03$] & $-1.67$ & $<.001$ \\
    T2 $-$ B0 & $-4.31$ & [$-6.08$, $-2.54$] & $-1.47$ & $<.001$ \\
    T3 $-$ B0 & $-1.13$ & [$-3.02$, $+0.76$] & $-0.36$ & .436 \\
    T2 $-$ T1 & $+0.44$ & [$-1.33$, $+2.20$] & $+0.15$ & .601 \\
    T3 $-$ T1 & $+3.62$ & [$+1.83$, $+5.40$] & $+1.22$ & .003 \\
    T3 $-$ T2 & $+3.18$ & [$+1.18$, $+5.18$] & $+0.96$ & .014 \\
    \addlinespace[2pt]
    \multicolumn{5}{@{}l}{\textit{Expressiveness}} \\
    T1 $-$ B0 & $-4.05$ & [$-6.38$, $-1.72$] & $-1.05$ & .016 \\
    T2 $-$ B0 & $-2.49$ & [$-5.36$, $+0.39$] & $-0.52$ & .252 \\
    T3 $-$ B0 & $-0.69$ & [$-2.49$, $+1.10$] & $-0.23$ & .418 \\
    T2 $-$ T1 & $+1.56$ & [$+0.21$, $+2.91$] & $+0.70$ & .107 \\
    T3 $-$ T1 & $+3.36$ & [$+1.20$, $+5.52$] & $+0.94$ & .027 \\
    T3 $-$ T2 & $+1.79$ & [$-0.89$, $+4.48$] & $+0.40$ & .341 \\
    \addlinespace[2pt]
    \multicolumn{5}{@{}l}{\textit{Authentic pride}} \\
    T1 $-$ B0 & $-5.05$ & [$-6.62$, $-3.49$] & $-1.95$ & $<.001$ \\
    T2 $-$ B0 & $-4.10$ & [$-5.87$, $-2.33$] & $-1.40$ & .001 \\
    T3 $-$ B0 & $-0.05$ & [$-1.30$, $+1.20$] & $-0.02$ & .930 \\
    T2 $-$ T1 & $+0.95$ & [$-0.27$, $+2.16$] & $+0.47$ & .229 \\
    T3 $-$ T1 & $+5.00$ & [$+3.36$, $+6.64$] & $+1.84$ & $<.001$ \\
    T3 $-$ T2 & $+4.05$ & [$+2.08$, $+6.02$] & $+1.24$ & .002 \\
    \bottomrule
  \end{tabular}
\end{table}

\subsection{Free Testing Study Part}

\begin{figure}[t]
    \centering
    \figbox{\figcol}{%
    \includegraphics[width=\figcol]{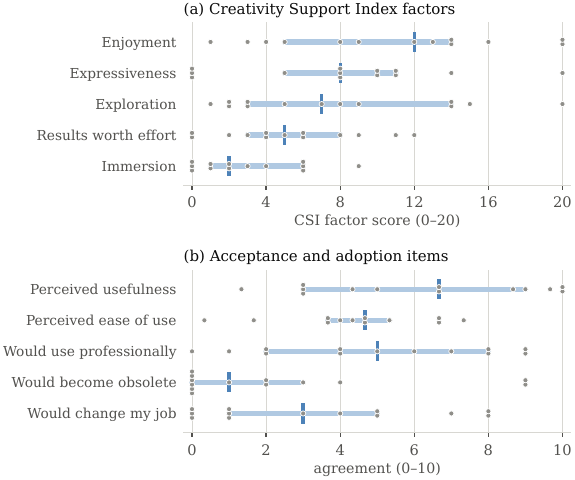}
    \caption{Response distributions for the Free Testing Study Part: each dot is one participant, placed at their exact score with ties stacked, plus median (tick) and interquartile range (bar). At $N=13$ we show individual responses rather than means. (a)~\gls{csi} factor scores (0--20, two items per factor). (b)~Acceptance measures (0--10); perceived usefulness and ease of use are three-item means, the other three single items; on the two threat items, low values indicate an absence of felt threat.}
    \label{fig:freetesting}
    \Description{Two dot plots, one row per measure, each dot one participant at
      their exact value. A tick marks the median, a bar the
      interquartile range. (a) Creativity Support Index factors on a
      zero-to-twenty scale, medians: enjoyment 12, expressiveness 8,
      exploration 7, results worth effort 5, immersion 2. (b) Acceptance
      measures on a zero-to-ten scale, medians: usefulness 6.67, ease of
      use 4.67, would use professionally 5, would become obsolete 1,
      would change my job 3.}
    }
\end{figure}

\paragraph{Creativity support.}
We administered the \gls{csi}~\cite{cherry2014quantifying} on the study's discrete 0--10 format; the instrument's native format is a continuous slider over the same 0--10 range, so the scoring arithmetic is unchanged. Because the prototype has no collaboration features, the two collaboration items were scored as~0 while the paired comparisons still assigned that factor a share of the weight; the resulting overall score of M = 28.67 (SD = 19.78) is therefore a lower bound; rescored on only the ten comparisons among the five applicable factors, it is M = 32.65 (SD = 20.34). We report the factor profile instead, drawing no comparison to published \gls{csi} scores.
At $N=13$ we report the factor profile as a distribution rather than as means (\autoref{fig:freetesting}a). On the 0--20 factor scale, the ranking by median was enjoyment (Mdn = 12, interquartile range (IQR) [5, 14]), expressiveness (Mdn = 8, IQR [5, 11]), exploration (Mdn = 7, IQR [3, 14]), results-worth-effort (Mdn = 5, IQR [3, 8]) and immersion (Mdn = 2, IQR [1, 6]). The three highest-rated factors each span nearly the full scale: expressiveness ranged from~0 (three participants) to the maximum (one).

\paragraph{Acceptance and usability.}
For the adapted \gls{tam} measures, perceived usefulness was M = 6.18 (SD = 3.09, Mdn = 6.67, $\alpha$ = .973) and perceived ease of use M = 4.49 (SD = 1.96, Mdn = 4.67, $\alpha$ = .728), placing usefulness above and ease of use below the scale midpoint of~5.0.
Our custom willingness-to-use dimension did not form a scale ($\alpha$ = .507) because it combined behavioural intention with two items about professional threat, which this sample did not experience as related. We therefore report intention and threat separately.

Intention averaged exactly at the scale midpoint (M = 5.00, SD = 3.11; Mdn = 5.0, IQR [2, 8]), but this is an artefact of aggregation rather than a neutral verdict: the responses split, with six participants at~4 or below, five at~7 or above, and two in between (\autoref{fig:freetesting}b). The sample therefore split into participants who would adopt this kind of support and participants who would not. That split was not arbitrary: intention covaried strongly with how much participants enjoyed working with the prototype ($r=.78$, 95\% CI [.41, .93]); because both are self-reports collected at the same time, we read this as one underlying disposition toward the tool rather than as evidence that enjoyment drives adoption.

The two-item threat scale ($\alpha$ = .84) was low (M = 2.81): participants largely did \emph{not} see this kind of support as making them obsolete or as changing their job too much (on the obsolescence item, six of 13 responded at~0 while two responded at~9).

The \gls{sus}-derived usability index was M = 70.15 (SD = 15.49, $\alpha$ = .801). Because we administered the \gls{sus} in German translation and on the study's uniform 0--10 format, we report this value descriptively and refrain from comparisons against published norms, which are based on the canonical five-point English version.

\subsection{Qualitative Feedback}
\label{subsubsec:QF}
We analyzed the open-ended responses with the same thematic analysis approach as the interviews~\cite{braun2006using}, coded in \textit{Atlas.ti}~\cite{web:atlasti} with participants anonymized as \textit{P01} to \textit{P13}, yielding four themes; responses were given in German and quotes are translated. The full code system is provided in \autoref{app:codes}.

\paragraph{Usefulness in bounded and preparatory tasks.}
Participants perceived the prototype as most useful for narrow, concrete, and timing-related tasks (\textit{P01}, \textit{P02}, \textit{P05}, \textit{P07}, \textit{P11}, \textit{P12}, \textit{P13}), particularly footsteps, simple everyday sounds, and synchronization events; usefulness dropped once tasks moved beyond individual events: generation was \enquote{certainly interesting for individual sounds, but not satisfactory for the complete soundtrack of a scene} (\textit{P11}). Spotting was repeatedly described as valuable (\textit{P05}--\textit{P11}), by two participants explicitly for the structure it imposed: it \enquote{brings structure and order} (\textit{P07}) and provides a \enquote{starting point that one can work through first} (\textit{P05}). Participants engaged with it as a running analysis rather than a fixed set of markers, asking for an adjustable level of detail and colour-separated marker lanes for Foley and \gls{sfx} (\textit{P05}) and for scene-wise splitting onto subtracks (\textit{P03}); two reported that on their own material it returned only the markers of the study scene (\textit{P03}, \textit{P04}). The material step stayed with the designer: \enquote{the precise search in my sound database I formulate myself anyway} (\textit{P07}). Generated output was more often valued for exploration (initial ideas for unreal environments) than for direct, unchanged use (\textit{P01}, \textit{P05}, \textit{P06}, \textit{P08}, \textit{P11}).

\paragraph{Requirements for control and outputs.}
\begin{loosepar}
Readiness for professional adoption was tied to stronger control and substantially more production-ready output, with participants naming concrete conditions rather than rejecting \gls{ai} support in principle. Six (\textit{P02}--\textit{P05}, \textit{P12}, \textit{P13}) pointed to a lack of meaningful ways to shape, constrain, and refine results; three framed unpredictability itself as the barrier: results were too \enquote{arbitrary} and ultimately like \enquote{gambling} (\textit{P07}). Eight required substantially higher output quality, describing results as noisy, artificial, or not meeting sonic expectations; a recurring issue was mixed material where a \enquote{dry, clean foley sound} was wanted (\textit{P13}), and three requested cleaner, separated output in stereo or multichannel format.
\end{loosepar}

\paragraph{Workflow friction and prototype limitations.}
Five participants described the interaction as too slow and effortful, dominated by waiting and repeated attempts, and three saw no workflow advantage over established tools: it was \enquote{much faster to search the sound library in the classical way} (\textit{P05}). Much of the remaining criticism attached to the prototype rather than to the concepts: six named the missing preview, and criticism of recommendation was in several cases tied explicitly to the constrained test library rather than to retrieval as a concept (\textit{P08}, \textit{P11}).

\paragraph{AI as assistance, not creative replacement.}
Two participants welcomed \gls{ai} for tedious preparatory work but not for creative decisions (\textit{P07}, \textit{P12}), with \textit{P12} wanting a tool for \enquote{annoying no-brain tasks} such as spotting and scene segmentation, while one described a tool that could directly realize sonic ideas as catastrophic, making them redundant (\textit{P01}). \textit{P01} drew the consequence explicitly: they welcomed that the output was \enquote{mostly unusable} for their own sonic intentions and asked that the tool \enquote{please not be made more perfect}, valuing it for the unforeseen and for ideas \enquote{that one can then engage with creatively} rather than for producing deliverable sound.

\subsection{Follow-up Survey on the Revised Prototype}
\label{subsec:followup}
\begin{figure}[t]
  \centering
  \figbox{\figcol}{%
  \includegraphics[width=\figcol]{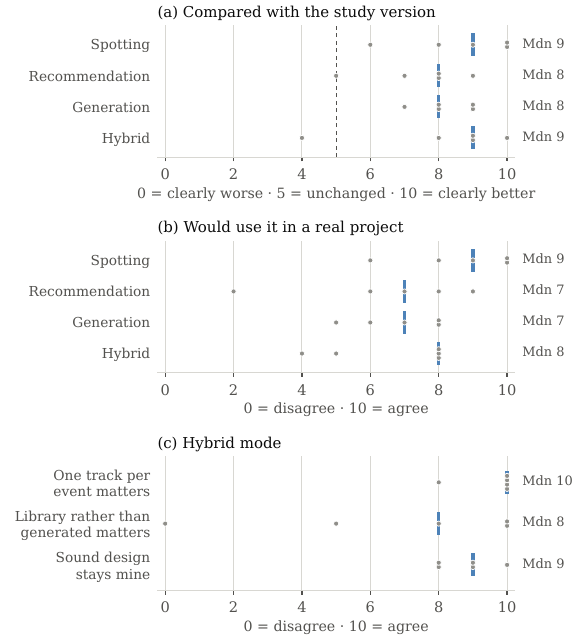}
  \caption{Follow-up survey, the five respondents from the analysed sample, rating screen-recorded demonstrations of the revised system: each dot is one response, the tick the median. (a)~Each function compared with the version used in the study (dashed line: unchanged). (b)~Willingness to use it in a real project. (c)~Statements on the hybrid mode.}
  \label{fig:followup}
  \Description{Three dot plots on a 0 to 10 scale, five dots per row. (a)
    Compared with the study version: spotting median 9, recommendation 8,
    generation 8, hybrid 9; all dots lie at or right of the dashed line at
    5 except one hybrid rating of 4. (b) Would use it in a real project:
    spotting median 9, recommendation 7 with one rating of 2, generation
    7, hybrid 8. (c) Hybrid mode: one track per event matters, median 10;
    library rather than generated sounds matters, median 8 with one
    rating of 0; the sound design stays mine, median 9, all ratings 8 or
    higher.}
  }
\end{figure}

Rating each function against the version they had used, the five respondents from the analysed sample placed every function above \enquote{unchanged} (medians 8--9), with one rating of 4 for the hybrid mode (Figure~\ref{fig:followup}a). Their willingness to use the hybrid mode in a real project (median 8) lay within the range of the individual functions (medians 7--9), which included one rating of 2 for recommendation (Figure~\ref{fig:followup}b). On the hybrid mode itself, all five agreed that the sound design would remain their own (median 9, minimum 8) and that one track per event matters (median 10); that the delivered sounds are library recordings rather than generated ones drew a median of 8 and one rating of 0 (Figure~\ref{fig:followup}c).

\section{Discussion}
\label{sec:discussion}

\subsection{Interpretation of the Empirical Findings}
\label{subsec:interpretation}
Contribution-related experience was preserved when support structured the work, but was lower when the system supplied sound material, whether retrieved or generated. Expressiveness was the exception: only retrieval differed from the baseline, and its omnibus effect was the weakest of the four constructs. This pattern tentatively suggests that prompt-based steering preserves participants' sense of expressing their own intent better than it preserves authorship or pride. However, because generation and retrieval did not differ significantly, we do not interpret this contrast further. Because spotting was implemented as a Wizard-of-Oz component, T3 reflects the perceived value of marker-based guidance rather than automated spotting performance. The open-ended feedback indicates that the simulation held: participants engaged with spotting as a live analysis, requesting refinements such as adjustable detection granularity and automatic grouping of Foley regions, and the two who applied it to their own material during free testing, after the guided comparison had concluded, read the returned study-scene markers as a malfunction rather than as a simulation even though the simulation had been disclosed at the start of that part. The T3 ratings therefore reflect guidance participants believed to be automated, not guidance they knew to be human-made.

Three caveats limit this interpretation. First, the four constructs were strongly intercorrelated and are therefore better understood as related facets of contribution-related experience than as fully independent outcomes. Second, our pride items cannot be cleanly separated from satisfaction with the output, making the largest observed effect also the one most entangled with the quality of the supplied material. Third, each condition covered at most ten minutes of work on a single 44-second scene. What the constructs capture is therefore the immediate experience of contributing to one short piece of work, measured directly afterwards, and not the professional self-understanding that forms across a project or a career. We read the differences between conditions as differences in that immediate experience. This is a limit and also the strength of the design: the same person worked on the same scene under all four conditions, in counterbalanced order, so the differences between conditions can be attributed to the support and not to the task or the person. Whether they persist over longer use is for a hands-on study.

The free-testing measures, which covered retrieval and generation only, suggest that the system supported exploration more readily than sustained productive work, a pattern game sound practitioners also report from their own practice~\cite{zeng2026generative}. Participants did not reject the concept itself, with usefulness ratings above the midpoint, but ease of use remained below the midpoint and the system was not yet ready for routine professional use. Adoption intention was polarized rather than centered around a neutral position, separating participants who saw themselves using this form of support from those who did not. Importantly, participants generally did not report feeling professionally threatened. The observed reductions in authorship, ownership, and pride therefore occurred without a corresponding sense of professional displacement. The cost measured in the guided comparison is therefore a practical problem rather than a hypothetical one: part of the sample would adopt the very support that carried it.

\subsection{Discussion of RQ1: Effects of Support Concepts on Contribution-Related Experiences}
\label{subsec:rq1}
\gls{rq}1 can be answered directly from the guided comparison. Support concepts affected perceived authorship, psychological ownership, expressiveness, and authentic pride according to whether they contributed material to the resulting sound design. Guidance-oriented support preserved these experiences, whereas direct retrieval and generation did not, on three of the four constructs; on expressiveness only retrieval fell below the baseline; the latter two also did not differ significantly from each other.
This finding does not imply that participants rejected direct \gls{ai} contribution in principle: they were more open to it where they could steer the process and outputs were workable, consistent with the interviews. What the comparison adds is the location of the boundary. Retrieval supplied real, professionally recorded material from an archive and still cost as much as generation, so the boundary was not between synthetic and recorded material, nor between degrees of automation: it ran along who supplied the material that became part of the deliverable. This makes T1 a control for the most obvious competing explanation, that the drops merely track the immaturity of generated audio. Its material was professionally recorded rather than synthesised, and it still fell as far as generation did: the two did not differ significantly on any of the four constructs. Whatever the drops are a response to, it is not the difference between synthesised and recorded sound.

The qualitative data reinforce this interpretation and show participants defending the boundary deliberately. What sound designers deliver, and what carries their credit, is the sound itself, and against that deliverable the three support concepts form a gradation in principle: generation \emph{replaces} it, retrieval \emph{feeds} existing material into it, and spotting never touches it, only the process that leads there. Our participants, however, did not respond to the gradation but to a binary: T1 and T2 did not differ significantly on any construct, so what registered was not how far the system reached into the deliverable, only whether it reached into it at all. \textit{P01} asked that the tool \enquote{please not be made more perfect}, valuing it for ideas rather than for deliverable sound; \textit{P07} accepted the markers while formulating \enquote{the precise search in my sound database} themselves; and the interviewees had drawn the same line before the system existed, insisting on the final say over creative steps (Section~\ref{subsec:predicted-boundary}). \textit{P01}'s account also challenges a purely quality-based reading of the drops: the deficient output was, for this participant, the acceptable part. The distinction was whether the system produced the deliverable or supported the participant in producing it.

\subsection{Design Implications: Two Directions}
\label{subsec:composed}
\begin{figure*}[htb]
  \centering
  \figbox{\figfull}{%
  \includegraphics[width=\figfull]{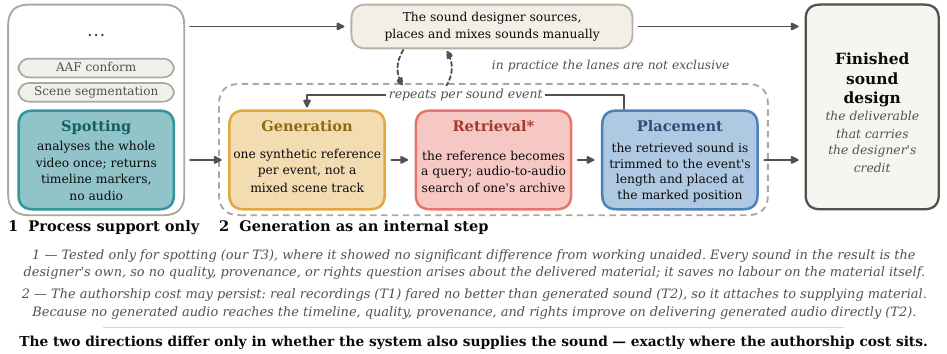}
  \caption{The two design directions our results imply, drawn as one pipeline that forks after spotting: the upper lane stays manual, the lower one, the composition of generation and archive retrieval we propose, passes through the audio path, and they meet only in the deliverable. Spotting is the only instance of direction~1 we measured; the grey boxes above it are further process-support tasks our participants named. The asterisk marks that retrieval queries by the generated reference rather than by video and metadata as our T1 did, so no generated audio reaches the timeline.}
  \label{fig:composed}
  \Description{A diagram of one pipeline that forks after spotting into two lanes
    and rejoins in the deliverable. Spotting sits at the left; above it
    two greyed boxes name further tasks of the same class, scene
    segmentation and conforming a supplied edit into the designer's own
    template, with an ellipsis for further ones. The upper lane,
    direction one, holds a single box in which the designer sources,
    places and mixes manually. The lower lane, direction two, is a
    dashed frame chaining generation, then retrieval queried by the
    generated reference, then placement, looping per sound event. Both
    lanes end in the finished sound design. Two notes beneath the
    diagram, set as readable text, compare the lanes.}
  }
\end{figure*}

Our results point to two design directions, which trade against each other (\autoref{fig:composed}). One removes generative audio from the deliverable path altogether; the other keeps it but demotes it to an internal step. The fact that we draw two directions rather than one follows from the adoption split (\autoref{sec:results}): the sample divided into participants who would adopt material-supplying support and participants who would not, and no single direction serves both.

The first direction follows most directly from the authorship result: leave the material to the designer entirely and build only support that structures the work, a class that commercial tools are beginning to occupy~\cite{web:sonicalchemist}. Spotting is one instance of that class and the only one we measured, but our participants named others unprompted, and all of them craft-specific rather than generic productivity support. \textit{P12} listed dividing the video into scenes, conforming an \gls{aaf} into their own session template, and preparing deliverables as the \enquote{annoying no-brain tasks} they wanted automated; others asked for richer organisation of the markers themselves, from colour-separated lanes for Foley and \gls{sfx} and an adjustable level of detail (\textit{P05}) to clip groups marking each event's length. Such support asks nothing of generative audio quality and keeps the delivered material outside the training-data provenance question entirely; that it also shows no measurable cost in contribution-related experience, however, we can claim only for spotting, the one member of the class we tested. What it gives up is what participants named as their most concrete generative use case: the labour saved by not having to record or search for each sound.

The second direction composes the three support concepts rather than choosing between them. We evaluated them as alternatives; read together, our results suggest they are better understood as complementary stages. Three findings motivate the composition: all five interviewees named retrieval from their own archives; generation was valued for isolated events but not for whole scenes; and placement guidance was the only support concept that showed no measurable cost in contribution-related experience. The pipeline would decompose the picture into discrete sound events, generate one isolated candidate per event, use that candidate as a retrieval query rather than as deliverable audio, and place the retrieved recording, trimmed to the event's length, at the marked position. Querying by the generated candidate makes retrieval an audio-to-audio comparison, removing the metadata dependence that limited our own recommendation feature (Section~\ref{sec:concept}), and keeps generated audio off the timeline, so the output-quality threshold and the training-data provenance concerns do not attach to the delivered material.

\subsection{Discussion of RQ2: Generative Audio in a Form Professionals Would Adopt}
\label{subsec:rq2}
\gls{rq}2 asks how generative audio can contribute to film sound design in a form professionals would adopt, and how they assess such a design. Our answer to the first part is the hybrid mode. It follows what participants asked for in the interviews and the free testing, not the authorship result: recordings from an archive rather than generated sound, production quality, clean and separable material, one sound per event at the marked position, and generation only for isolated events and ideas. The hybrid mode keeps generation in the one role participants valued, the candidate for an isolated event, and delivers only what retrieval finds. Because the delivered material is a library recording, quality and provenance become questions about the query, not about the deliverable.

For the second part, the follow-up survey gives a first indication. Four of the five respondents rated the hybrid mode an improvement over the three functions used separately, and their willingness to use it in a real project lay within the range of the individual functions. What they attended to were the two things the composition changes: the placement of the material, since one track per event mattered to all five, and, for three of them, its provenance as library rather than generated sound.

What the design does to authorship remains open. All five respondents expected the sound design to remain their own, but they had watched the system work and not worked with it, and expectation and experience have diverged once before in this study: the interviewees named archive retrieval as the relief they wanted, and the participants who then used it rated it as costly as generation. Delivering real recordings therefore does not by itself preserve authorship. Whether the cost carries over to the hybrid mode depends on what our study did not vary: whether material from one's own archive is experienced as one's own contribution, whether it matters that the system \emph{suggests} rather than \emph{executes}, and how much of the deliverable the system supplies. Each of our conditions applied one function to a whole scene, so the cost we measured may be an upper bound. Whether the sound design remains theirs in use is the question for a hands-on study.

\section{Limitations and Future Work}
\label{sec:limitations}
The final sample was small and homogeneous: N = 13 participants, all of whom identified as male. Recruitment covered a large share of the professionally organised film sound community without demographic criteria; the imbalance mirrors the profession, in which women accounted for 4\% of sound designers on the top 250 U.S. films of 2019~\cite{lauzen2020celluloid}, make up about 4\% of film and sound professionals in Germany~\cite{web:vdtwomen}, and appear at similarly low rates in historical records of British film sound work~\cite{bell2017learning}. Nevertheless, our findings may not generalise to women or practitioners outside this largely German-speaking professional context. The remote, self-guided study also reduced experimental control, while the guided comparison relied on four short tasks on a single scene, limiting our ability to capture constructs such as ownership and pride that may develop through sustained engagement.

Three of the thirteen participants had also taken part in the formative interviews. They therefore evaluated concepts they had helped to select, which may have shaped how they judged the prototype. The data gave no indication that the overlap favoured the system or produced our result: without the three, the effects on authorship, ownership, and pride were of similar size, spotting still did not differ significantly from the baseline, and only the already weaker effect on expressiveness lost significance. With three people this comparison is descriptive; a replication should recruit the two groups separately.

\begin{loosepar}
The sample size limits resolution in one direction only: it raises the bar for significance rather than lowering it, but our non-significant results carry no such protection and show an absence of detectable difference, not equivalence. This includes the two our argument leans on, T3 against the baseline and T1 against T2.
\end{loosepar}

A measurement limitation affects our central comparison: our authentic pride items cannot be cleanly separated from satisfaction with the output, as one asks participants whether they \enquote{created the best possible sound design} and all three moved almost identically across conditions. Because output quality was a recurring complaint, lower pride may reflect either reduced personal contribution or dissatisfaction with the supplied material. Separating the two would require conditions matched on output quality or per-condition quality ratings.

The comparison involved alternatives at different stages of maturity. T3 used expert-produced spotting markers from an actual production pass, whereas T1 and T2 used state-of-the-art retrieval and generation systems. Differences between conditions therefore reflect both the form and the quality of support, and our findings should be read in light of current model capabilities. The positive reception of spotting supports the value of workflow guidance as a concept rather than the performance of automated spotting. The prototype was also limited by a constrained subset of the BBC Sound Effects archive~\cite{web:bbcsfx}, the latency and short-clip constraints of the integrated generation models~\cite{cheng2025mmaudio,shan2025hunyuanvideo}, Wizard-of-Oz spotting, and the absence of a preview function.

The evidence for \gls{rq}2 is weaker still. The follow-up survey had five respondents from the analysed sample, who rated screen-recorded demonstrations on items written for that survey, without using the revised prototype and without the authorship battery of the main study. It shows how designers who had used the earlier version received the revision, not what working with it does to their sense of authorship; and those who respond to a voluntary follow-up eight months later are likely those who remained interested in the tool.

The most immediate direction is a hands-on evaluation of the revised prototype that measures the four constructs under SRA against unaided work. Automated spotting is now implemented; the next step is to measure its accuracy and latency under realistic conditions and to compare it with event labels read from the generator itself~\cite{tateishi2026mmaudiolabel}. Joint audio-visual embeddings~\cite{girdhar2023imagebind,guzhov2022audioclip,wu2022wav2clip} could let the picture itself join the query. For generation, user control, output quality, and the practical usability of generated sounds remain open questions.

The same study could separate the three factors that our design left confounded: familiarity with the material, by indexing the designer's own archive against an unfamiliar library of comparable size and quality; the share of the result the system supplies, by varying how many of a scene's events it fills; and the locus of the final decision, by having the system either place the retrieved recording or only mark the event, a contrast our spotting condition could not make because it only ever suggested.

Finally, the pattern behind SRA, generated material as an intermediate step rather than the deliverable, still has to be applied and tested in other domains of film production. For picture, a generated shot could serve as the query for real footage from stock libraries, archives, or a production's own rushes, which would make it synthetic reference video (SRV); a generated still could do the same for location photographs or reference images, as VisRet already does for knowledge-intensive image retrieval~\cite{wu2026visret}. In animation, a generated clip could serve as the reference from which a scene is rebuilt in 3D, or as the query for assets and motion-capture clips in a studio's library. These domains differ from sound in what their archives hold and in how closely a retrieved match has to fit the scene, so it would need to be studied for each whether the benefits for quality and rights hold, and how the approach affects authorship.

\section{Conclusion}
\label{sec:conclusion}
We built three forms of \gls{ai} support that professional film sound designers envisioned (scene-aware recommendation, scene-aware generation, and spotting guidance) into the \gls{daw} they actually work in, and had 13 of them use it in their own Pro Tools environments: in a controlled first-encounter comparison on a short repeated task, and in free use. Two findings emerged that speak beyond the prototype itself.

First (\gls{rq}1), contribution-related experience did not decline with how much the system automated; it depended on whether the system contributed audio material to the delivered result. Spotting guidance touched only an intermediate step; every sound in the result remained their own, and the four constructs showed no significant differences from working unaided. Recommendation and generation, by contrast, placed system-supplied material into the result itself; they reduced the constructs with large effects and did not differ significantly from one another, even though recommendation supplied real, professionally recorded material. The boundary professional sound designers appear to monitor therefore runs along material authorship, not degree of automation, and in our data it is near-binary: what mattered was not how far the system reached into the sound they deliver, but whether it reached into it at all. Spotting, the only form of support that showed no measurable cost, addresses a question prior systems leave to the designer: not what a sound is like, but when and where sound is required.

Second (\gls{rq}2), the form of generative audio our participants would adopt is one that delivers nothing generated. In synthetic reference audio, the method we propose, the generated sound serves only as the query by which a real recording from the library is found and placed at the spotted event, which meets their requirements for quality and provenance. Adoption, however, is not authorship. The five participants who assessed the revised prototype rated it an improvement, with one exception, and expected the sound design to remain theirs. Whether it would is open: the system still supplies the delivered material, which is what cost authorship in our study, so the cost may remain. Confirming either outcome requires a hands-on study. The plugin, its backend services, and a prebuilt search index are available as open source, so that the method can be used and studied with other libraries.

Taken together, these separate two things that discussions of \gls{ai} in creative work routinely conflate: whether professionals would adopt a tool, and whether using it leaves them the authors of the result. Our results suggest they can move independently, and the two design directions we draw from them make the trade concrete: building only support that structures the work leaves the delivered material entirely to the designer but saves no labor on it, whereas the arrangement most likely to satisfy our participants' stated preferences supplies material again, and may therefore keep the authorship cost. Establishing whether it does requires varying the source of supplied material, whether the system suggests or executes, and how much of the deliverable the system supplies, three things our design could not separate, and the most direct next step.

\begin{acks}
We thank the professional film sound designers who took part in the expert interviews and the user study for their time and their candid feedback.
We also thank the University of Television and Film Munich (HFF M\"unchen) for its support of this project, and LMU Munich for financing this research. This research was enabled by the Hightech Agenda Bavaria.
\end{acks}

\section*{Ethics and Privacy Statement}

The study received approval from the responsible ethics committee. Participation was voluntary and based on informed consent; participants were informed of their right to withdraw and were compensated regardless of completion. Interview participants provided separate consent for the publication of translated quotes, and all participants are reported only under pseudonyms.

Participants were not informed in advance that the markers used for spotting had been authored rather than computed; what they were told was accurate, constituting incomplete disclosure rather than deception. This was disclosed at the start of the free-testing part, after all spotting measures had been collected; no separate debriefing followed, and consent remained withdrawable throughout in accordance with the General Data Protection Regulation.

Two risks follow from the subject matter. First, the integrated models may be trained on audio whose creators did not consent to model training, a concern our participants raised. Second, our findings concern perceived authorship, not employment, and do not lessen the risk of job displacement.

\bibliographystyle{ACM-Reference-Format}
\bibliography{bibliography,web-bibliography}

@book{ament2014foley,
  title     = {The Foley Grail: The Art of Performing Sound for Film, Games, and Animation},
  author    = {Ament, Vanessa Theme},
  year      = {2014},
  edition   = {2},
  publisher = {Routledge},
  doi       = {10.4324/9780203766880}
}

@inproceedings{avanzini2025study,
	title        = {A Study on the Adoption and Usage of Digital Audio Workstations},
	author       = {Avanzini, Federico and Della Longa, Riccardo and Fantini, Davide and Ludovico, Luca A. and Presti, Giorgio},
	year         = 2025,
	booktitle    = {Proceedings of the 22nd Sound and Music Computing Conference (SMC 2025)},
	pages        = {136--143},
	publisher    = {Institute of Electronic Music and Acoustics, University of Music and Performing Arts Graz},
	address      = {Graz, Austria},
	doi          = {10.5281/zenodo.15843019}
}

@article{bell2017learning,
	title        = {Learning to Listen: Histories of Women's Soundwork in the British Film Industry},
	author       = {Bell, Melanie},
	year         = 2017,
	journal      = {Screen},
	volume       = {58},
	number       = {4},
	pages        = {437--457},
	doi          = {10.1093/screen/hjx037}
}

@inproceedings{bain2021frozen,
	title        = {Frozen in Time: A Joint Video and Image Encoder for End-to-End Retrieval},
	author       = {Bain, Max and Nagrani, Arsha and Varol, G{\"u}l and Zisserman, Andrew},
	year         = 2021,
	booktitle    = {Proceedings of the IEEE/CVF International Conference on Computer Vision},
	pages        = {1708--1718},
	doi          = {10.1109/iccv48922.2021.00175}
}

@inproceedings{benita2025cafa,
	title        = {{CAFA}: A Controllable Automatic Foley Artist},
	author       = {Benita, Roi and Finkelson, Michael and Halperin, Tavi and Sterkin, Gleb and Adi, Yossi},
	year         = 2025,
	booktitle    = {Proceedings of the IEEE/CVF International Conference on Computer Vision (ICCV)},
	pages        = {15917--15926},
	doi          = {10.1109/ICCV51701.2025.01477}
}

@article{braun2006using,
	title        = {Using Thematic Analysis in Psychology},
	author       = {Braun, Virginia and Clarke, Victoria},
	year         = 2006,
	journal      = {Qualitative Research in Psychology},
	publisher    = {Taylor \& Francis},
	volume       = 3,
	number       = 2,
	pages        = {77--101},
	doi          = {10.1191/1478088706qp063oa}
}

@article{braun2021one,
	title        = {One Size Fits All? What Counts as Quality Practice in (Reflexive) Thematic Analysis?},
	author       = {Braun, Virginia and Clarke, Victoria},
	year         = 2021,
	journal      = {Qualitative Research in Psychology},
	publisher    = {Taylor \& Francis},
	volume       = 18,
	number       = 3,
	pages        = {328--352},
	doi          = {10.1080/14780887.2020.1769238}
}

@inbook{brooke1996sus,
	title        = {{SUS}: A Quick and Dirty Usability Scale},
	author       = {Brooke, John},
	year         = 1996,
	month        = jun,
	booktitle    = {Usability Evaluation in Industry},
	publisher    = {CRC Press},
	pages        = {207--212},
	doi          = {10.1201/9781498710411-35},
	isbn         = 9780429157011
}

@inproceedings{calderwood2020novelists,
	title        = {How Novelists Use Generative Language Models: An Exploratory User Study},
	author       = {Calderwood, Alex and Qiu, Vivian and Gero, Katy Ilonka and Chilton, Lydia B},
	year         = 2020,
	booktitle    = {Joint Proceedings of the Workshops on Human-AI Co-Creation with Generative Models and User-Aware Conversational Agents co-located with 25th International Conference on Intelligent User Interfaces (IUI 2020)},
	series       = {CEUR Workshop Proceedings},
	volume       = 2848,
	publisher    = {CEUR-WS.org},
	url          = {https://ceur-ws.org/Vol-2848/HAI-GEN-Paper-3.pdf}
}

@inproceedings{chen2020vggsound,
	title        = {{VGGSound}: A Large-Scale Audio-Visual Dataset},
	author       = {Chen, Honglie and Xie, Weidi and Vedaldi, Andrea and Zisserman, Andrew},
	year         = 2020,
	booktitle    = {ICASSP 2020 -- IEEE International Conference on Acoustics, Speech and Signal Processing},
	pages        = {721--725},
	doi = {10.1109/ICASSP40776.2020.9053174},
	organization = {IEEE}
}

@inproceedings{chen2025video,
	title        = {Video-Guided Foley Sound Generation with Multimodal Controls},
	author       = {Chen, Ziyang and Seetharaman, Prem and Russell, Bryan and Nieto, Oriol and Bourgin, David and Owens, Andrew and Salamon, Justin},
	year         = 2025,
	booktitle    = {2025 IEEE/CVF Conference on Computer Vision and Pattern Recognition (CVPR)},
	pages        = {18770--18781},
	doi          = {10.1109/cvpr52734.2025.01749}
}

@inproceedings{cheng2025mmaudio,
	title        = {{MMAudio}: Taming Multimodal Joint Training for High-Quality Video-to-Audio Synthesis},
	author       = {Cheng, Ho Kei and Ishii, Masato and Hayakawa, Akio and Shibuya, Takashi and Schwing, Alexander and Mitsufuji, Yuki},
	year         = 2025,
	booktitle    = {Proceedings of the IEEE/CVF Conference on Computer Vision and Pattern Recognition},
	pages        = {28901--28911},
	doi          = {10.1109/cvpr52734.2025.02691}
}

@article{cherry2014quantifying,
	title        = {Quantifying the Creativity Support of Digital Tools through the Creativity Support Index},
	author       = {Cherry, Erin and Latulipe, Celine},
	year         = 2014,
	month        = jun,
	issue_date   = {August 2014},
	journal      = {ACM Trans. Comput.-Hum. Interact.},
	publisher    = {Association for Computing Machinery},
	address      = {New York, NY, USA},
	volume       = 21,
	number       = 4,
	articleno    = 21,
	numpages     = 25,
	issn         = {1073-0516},
	url          = {https://doi.org/10.1145/2617588},
	doi          = {10.1145/2617588}
}

@book{chion2019audio,
	title        = {Audio-Vision: Sound on Screen},
	author       = {Chion, Michel},
	year         = 2019,
	publisher    = {Columbia University Press},
	doi          = {10.7312/chio18588}
}

@inproceedings{clark2018creative,
	title        = {Creative Writing with a Machine in the Loop: Case Studies on Slogans and Stories},
	author       = {Clark, Elizabeth and Ross, Anne Spencer and Tan, Chenhao and Ji, Yangfeng and Smith, Noah A},
	year         = 2018,
	booktitle    = {Proceedings of the 23rd International Conference on Intelligent User Interfaces},
	pages        = {329--340},
	doi          = {10.1145/3172944.3172983}
}

@inproceedings{comunita2024syncfusion,
	title        = {{SyncFusion}: Multimodal Onset-Synchronized Video-to-Audio Foley Synthesis},
	author       = {Comunit{\`a}, Marco and Gramaccioni, Riccardo F. and Postolache, Emilian and Rodol{\`a}, Emanuele and Comminiello, Danilo and Reiss, Joshua D.},
	year         = 2024,
	booktitle    = {ICASSP 2024 -- 2024 IEEE International Conference on Acoustics, Speech and Signal Processing (ICASSP)},
	pages        = {936--940},
	doi          = {10.1109/icassp48485.2024.10447063}
}

@article{davis1989technology,
	title        = {Perceived Usefulness, Perceived Ease of Use, and User Acceptance of Information Technology},
	author       = {Davis, Fred D},
	year         = 1989,
	journal      = {MIS Quarterly},
	publisher    = {Management Information Systems Research Center, University of Minnesota},
	volume       = 13,
	number       = 3,
	pages        = {319--340},
	doi          = {10.2307/249008}
}

@inproceedings{davis2016empirically,
	title        = {Empirically Studying Participatory Sense-Making in Abstract Drawing with a Co-Creative Cognitive Agent},
	author       = {Davis, Nicholas and Hsiao, Chih-PIn and Yashraj Singh, Kunwar and Li, Lisa and Magerko, Brian},
	year         = 2016,
	booktitle    = {Proceedings of the 21st International Conference on Intelligent User Interfaces},
	pages        = {196--207},
	doi          = {10.1145/2856767.2856795}
}

@article{de2023writing,
	title        = {Writing, Creativity, and Artificial Intelligence: ChatGPT in the University Context},
	author       = {de Vicente-Yag{\"u}e-Jara, Mar{\'\i}a-Isabel and L{\'o}pez-Mart{\'\i}nez, Olivia and Navarro-Navarro, Ver{\'o}nica and Cu{\'e}llar-Santiago, Francisco},
	year         = 2023,
	journal      = {Comunicar: Media Education Research Journal},
	publisher    = {ERIC},
	volume       = 31,
	number       = 77,
	pages        = {45--54},
	doi          = {10.3916/c77-2023-04}
}

@inproceedings{deterding2017mixed,
	title        = {Mixed-Initiative Creative Interfaces},
	author       = {Deterding, Sebastian and Hook, Jonathan and Fiebrink, Rebecca and Gillies, Marco and Gow, Jeremy and Akten, Memo and Smith, Gillian and Liapis, Antonios and Compton, Kate},
	year         = 2017,
	booktitle    = {Proceedings of the 2017 CHI Conference Extended Abstracts on Human Factors in Computing Systems},
	pages        = {628--635},
	doi          = {10.1145/3027063.3027072}
}

@article{draxler2024ai,
	title        = {The AI Ghostwriter Effect: When Users do not Perceive Ownership of AI-Generated Text but Self-Declare as Authors},
	author       = {Draxler, Fiona and Werner, Anna and Lehmann, Florian and Hoppe, Matthias and Schmidt, Albrecht and Buschek, Daniel and Welsch, Robin},
	year         = 2024,
	month        = feb,
	issue_date   = {April 2024},
	journal      = {ACM Trans. Comput.-Hum. Interact.},
	publisher    = {Association for Computing Machinery},
	address      = {New York, NY, USA},
	volume       = 31,
	number       = 2,
	articleno    = 25,
	numpages     = 40,
	issn         = {1073-0516},
	url          = {https://doi.org/10.1145/3637875},
	doi          = {10.1145/3637875}
}

@inproceedings{du2023conditional,
	title        = {Conditional Generation of Audio from Video via Foley Analogies},
	author       = {Du, Yuexi and Chen, Ziyang and Salamon, Justin and Russell, Bryan and Owens, Andrew},
	year         = 2023,
	booktitle    = {2023 IEEE/CVF Conference on Computer Vision and Pattern Recognition (CVPR)},
	pages        = {2426--2436},
	doi          = {10.1109/cvpr52729.2023.00240}
}

@article{el2024exploration,
	title        = {Exploration of Artificial Intelligence in Creative Fields: Generative Art, Music, and Design},
	author       = {Ardeliya, Vina El and Taylor, Joshua and Wolfson, Julia},
	year         = 2024,
	month        = {Apr.},
	journal      = {International Journal of Cyber and IT Service Management (IJCITSM)},
	volume       = 4,
	number       = 1,
	pages        = {40–46},
	doi          = {10.34306/ijcitsm.v4i1.149},
}

@inproceedings{elizalde2023clap,
	title        = {{CLAP}: Learning Audio Concepts from Natural Language Supervision},
	author       = {Elizalde, Benjamin and Deshmukh, Soham and Al Ismail, Mahmoud and Wang, Huaming},
	year         = 2023,
	booktitle    = {ICASSP 2023 -- IEEE International Conference on Acoustics, Speech and Signal Processing},
	pages        = {1--5},
	doi          = {10.1109/icassp49357.2023.10095889},
	organization = {IEEE}
}

@incollection{flueckiger2009sound,
	title        = {Sound Effects: Strategies for Sound Effects in Film},
	author       = {Fl{\"u}ckiger, Barbara},
	year         = 2009,
	booktitle    = {Sound and Music in Film and Visual Media: An Overview},
	publisher    = {Bloomsbury Publishing},
	doi          = {10.5040/9781628928969.ch-008}
}

@inproceedings{frid2020music,
	title        = {Music Creation by Example},
	author       = {Frid, Emma and Gomes, Celso and Jin, Zeyu},
	year         = 2020,
	booktitle    = {Proceedings of the 2020 CHI Conference on Human Factors in Computing Systems},
	pages        = {1--13},
	doi          = {10.1145/3313831.3376514}
}

@inproceedings{fu2025exploring,
	title        = {Exploring the Collaborative Co-Creation Process with AI: A Case Study in Novice Music Production},
	author       = {Fu, Yue and Newman, Michele and Going, Lewis and Feng, Qiuzi and Lee, Jin Ha},
	year         = 2025,
	booktitle    = {Proceedings of the 2025 ACM Designing Interactive Systems Conference},
	pages        = {1298--1312},
	doi          = {10.1145/3715336.3735829}
}

@article{finstad2010response,
  title   = {Response Interpolation and Scale Sensitivity: Evidence Against 5-Point Scales},
  author  = {Finstad, Kraig},
  journal = {Journal of Usability Studies},
  volume  = {5},
  number  = {3},
  pages   = {104--110},
  year    = {2010}
}

@article{ghose2020autofoley,
  author={Ghose, Sanchita and Prevost, John Jeffrey},
  journal={IEEE Transactions on Multimedia}, 
  title={AutoFoley: Artificial Synthesis of Synchronized Sound Tracks for Silent Videos With Deep Learning}, 
  year={2021},
  volume={23},
  number={},
  pages={1895-1907},
  doi={10.1109/TMM.2020.3005033}
  }

@article{ghose2022foleygan,
  author={Ghose, Sanchita and Prevost, John J.},
  journal={IEEE Transactions on Multimedia}, 
  title={FoleyGAN: Visually Guided Generative Adversarial Network-Based Synchronous Sound Generation in Silent Videos}, 
  year={2023},
  volume={25},
  number={},
  pages={4508-4519},
  doi={10.1109/TMM.2022.3177894}
  }

@misc{gemma2026technical,
	title        = {Gemma 4 Technical Report},
	author       = {{Gemma Team, Google DeepMind}},
	year         = 2026,
	eprint       = {2607.02770},
	archiveprefix = {arXiv},
	primaryclass = {cs.CL},
	doi          = {10.48550/arXiv.2607.02770}
}

@inproceedings{girdhar2023imagebind,
  title     = {ImageBind: One Embedding Space to Bind Them All},
  author    = {Girdhar, Rohit and El-Nouby, Alaaeldin and Liu, Zhuang and Singh, Mannat and Alwala, Kalyan Vasudev and Joulin, Armand and Misra, Ishan},
  booktitle = {Proceedings of the IEEE/CVF Conference on Computer Vision and Pattern Recognition (CVPR)},
  pages     = {15180--15190},
  year      = {2023},
  doi       = {10.1109/CVPR52729.2023.01457}
}

@inproceedings{guzhov2022audioclip,
  title     = {AudioCLIP: Extending CLIP to Image, Text and Audio},
  author    = {Guzhov, Andrey and Raue, Federico and Hees, J{\"o}rn and Dengel, Andreas},
  booktitle = {ICASSP 2022 -- 2022 IEEE International Conference on Acoustics, Speech and Signal Processing (ICASSP)},
  pages     = {976--980},
  year      = {2022},
  publisher = {IEEE},
  doi       = {10.1109/ICASSP43922.2022.9747631}
}

@book{holman2012sound,
	title        = {Sound for Film and Television},
	author       = {Holman, Tomlinson},
	year         = 2012,
	publisher    = {Routledge},
	doi          = {10.4324/9780240814322}
}

@inproceedings{huang2026mosound,
	title        = {{MoSound}: An Interactive Tool for Generative Sound Design in Motion Graphics},
	author       = {Huang, Jialin and Seetharaman, Prem and Langlois, Timothy Richard and Wei, Li-Yi and Kazi, Rubaiat Habib and Gingold, Yotam},
	year         = 2026,
	isbn         = {9798400722783},
	publisher    = {Association for Computing Machinery},
	address      = {New York, NY, USA},
	url          = {https://doi.org/10.1145/3772318.3791162},
	doi          = {10.1145/3772318.3791162},
	booktitle    = {Proceedings of the 2026 CHI Conference on Human Factors in Computing Systems},
	articleno    = 435,
	numpages     = 13,
	location     = {Barcelona, Spain},
	series       = {CHI '26}
}

@article{jeong2025read,
	title        = {Read, Watch and Scream! Sound Generation from Text and Video},
	author       = {Jeong, Yujin and Kim, Yunji and Chun, Sanghyuk and Lee, Jiyoung},
	year         = 2025,
	journal      = {Proceedings of the AAAI Conference on Artificial Intelligence},
	volume       = 39,
	number       = 17,
	pages        = {17590--17598},
	doi          = {10.1609/aaai.v39i17.33934}
}

@inproceedings{kamath2024sound,
	title        = {Sound Designer-Generative AI Interactions: Towards Designing Creative Support Tools for Professional Sound Designers},
	author       = {Kamath, Purnima and Morreale, Fabio and Bagaskara, Priambudi Lintang and Wei, Yize and Nanayakkara, Suranga},
	year         = 2024,
	booktitle    = {Proceedings of the 2024 CHI Conference on Human Factors in Computing Systems},
	pages        = {1--17},
	doi          = {10.1145/3613904.3642040}
}

@inproceedings{karras2020analyzing,
	title        = {Analyzing and Improving the Image Quality of {StyleGAN}},
	author       = {Karras, Tero and Laine, Samuli and Aittala, Miika and Hellsten, Janne and Lehtinen, Jaakko and Aila, Timo},
	year         = 2020,
	booktitle    = {Proceedings of the IEEE/CVF Conference on Computer Vision and Pattern Recognition},
	pages        = {8107--8116},
	doi          = {10.1109/cvpr42600.2020.00813}
}

@inproceedings{ko2023large,
	title        = {Large-Scale Text-to-Image Generation Models for Visual Artists' Creative Works},
	author       = {Ko, Hyung-Kwon and Park, Gwanmo and Jeon, Hyeon and Jo, Jaemin and Kim, Juho and Seo, Jinwook},
	year         = 2023,
	booktitle    = {Proceedings of the 28th International Conference on Intelligent User Interfaces},
	pages        = {919--933},
	doi          = {10.1145/3581641.3584078}
}

@inproceedings{krishna2017dense,
	title        = {Dense-Captioning Events in Videos},
	author       = {Krishna, Ranjay and Hata, Kenji and Ren, Frederic and Fei-Fei, Li and Niebles, Juan Carlos},
	year         = 2017,
	booktitle    = {Proceedings of the IEEE International Conference on Computer Vision (ICCV)},
	pages        = {706--715},
	doi          = {10.1109/ICCV.2017.83}
}

@techreport{lauzen2020celluloid,
	title        = {The Celluloid Ceiling: Behind-the-Scenes Employment of Women on the Top 100, 250, and 500 Films of 2019},
	author       = {Lauzen, Martha M.},
	year         = 2020,
	institution  = {Center for the Study of Women in Television and Film, San Diego State University},
	url          = {https://womenintvfilm.sdsu.edu/wp-content/uploads/2020/01/2019_Celluloid_Ceiling_Report.pdf}
}

@article{lee2025video,
	title        = {Video-Foley: Two-Stage Video-to-Sound Generation via Temporal Event Condition for Foley Sound},
	author       = {Lee, Junwon and Im, Jaekwon and Kim, Dabin and Nam, Juhan},
	year         = 2025,
	journal      = {IEEE Transactions on Audio, Speech and Language Processing},
	volume       = 33,
	pages        = {3813--3825},
	doi          = {10.1109/taslpro.2025.3597477}
}

@article{liu2024tell,
	title        = {Tell What You Hear from What You See --- Video to Audio Generation through Text},
	author       = {Liu, Xiulong and Su, Kun and Shlizerman, Eli},
	year         = 2024,
	journal      = {Advances in Neural Information Processing Systems},
	volume       = 37,
	pages        = {101337--101366},
	doi          = {10.52202/079017-3213}
}

@preprint{liu2025exploring,
	title        = {Exploring the User Experience of AI-Assisted Sound Searching Systems for Creative Workflows},
	author       = {Liu, Haohe and Deacon, Thomas and Wang, Wenwu and Paradis, Matt and Plumbley, Mark D},
	year         = 2025,
	archiveprefix = {arXiv},
	eprint       = {2504.15575},
	primaryclass = {cs.SD},
	doi          = {10.48550/arXiv.2504.15575}
}

@inproceedings{louie2020novice,
	title        = {Novice-AI Music Co-Creation via AI-Steering Tools for Deep Generative Models},
	author       = {Louie, Ryan and Coenen, Andy and Huang, Cheng Zhi and Terry, Michael and Cai, Carrie J},
	year         = 2020,
	booktitle    = {Proceedings of the 2020 CHI Conference on Human Factors in Computing Systems},
	pages        = {1--13},
	doi          = {10.1145/3313831.3376739}
}

@article{luo2022clip4clip,
	title        = {{CLIP4Clip}: An Empirical Study of {CLIP} for End to End Video Clip Retrieval and Captioning},
	author       = {Luo, Huaishao and Ji, Lei and Zhong, Ming and Chen, Yang and Lei, Wen and Duan, Nan and Li, Tianrui},
	year         = 2022,
	journal      = {Neurocomputing},
	publisher    = {Elsevier},
	volume       = 508,
	pages        = {293--304},
	doi          = {10.1016/j.neucom.2022.07.028}
}

@inproceedings{luo2023diff,
	title        = {Diff-Foley: Synchronized Video-to-Audio Synthesis with Latent Diffusion Models},
	author       = {Luo, Simian and Yan, Chuanhao and Hu, Chenxu and Zhao, Hang},
	year         = 2023,
	booktitle    = {Advances in Neural Information Processing Systems},
	editor       = {A. Oh and T. Naumann and A. Globerson and K. Saenko and M. Hardt and S. Levine},
	volume       = 36,
	pages        = {48855--48876},
	publisher    = {Curran Associates, Inc.},
	doi          = {10.52202/075280-2121}
}

@article{lewis2021measuring,
  title   = {Measuring User Experience With 3, 5, 7, or 11 Points: Does It Matter?},
  author  = {Lewis, James R.},
  journal = {Human Factors},
  volume  = {63},
  number  = {6},
  pages   = {999--1011},
  year    = {2021},
  doi     = {10.1177/0018720819881312},
  publisher = {SAGE Publications}
}

@inproceedings{mei2024foleygen,
  author={Mei, Xinhao and Nagaraja, Varun and Le Lan, Gael and Ni, Zhaoheng and Chang, Ernie and Shi, Yangyang and Chandra, Vikas},
  booktitle={2024 IEEE 34th International Workshop on Machine Learning for Signal Processing (MLSP)}, 
  title={Foleygen: Visually-Guided Audio Generation}, 
  year={2024},
  volume={},
  number={},
  pages={1-6},
  doi={10.1109/MLSP58920.2024.10734721}}

@inproceedings{miech2019howto100m,
	title        = {{HowTo100M}: Learning a Text-Video Embedding by Watching Hundred Million Narrated Video Clips},
	author       = {Miech, Antoine and Zhukov, Dimitri and Alayrac, Jean-Baptiste and Tapaswi, Makarand and Laptev, Ivan and Sivic, Josef},
	year         = 2019,
	booktitle    = {Proceedings of the IEEE/CVF International Conference on Computer Vision},
	pages        = {2630--2640},
	doi          = {10.1109/iccv.2019.00272}
}

@inproceedings{mirowski2023co,
	title        = {Co-Writing Screenplays and Theatre Scripts with Language Models: Evaluation by Industry Professionals},
	author       = {Mirowski, Piotr and Mathewson, Kory W. and Pittman, Jaylen and Evans, Richard},
	year         = 2023,
	isbn         = {9781450394215},
	publisher    = {Association for Computing Machinery},
	address      = {New York, NY, USA},
	url          = {https://doi.org/10.1145/3544548.3581225},
	doi          = {10.1145/3544548.3581225},
	booktitle    = {Proceedings of the 2023 CHI Conference on Human Factors in Computing Systems},
	articleno    = {355},
	numpages     = {34},
	location     = {Hamburg, Germany},
	series       = {CHI '23}
}

@article{muhammad2023guidelines,
	title        = {Guidelines for Repeated Measures Statistical Analysis Approaches with Basic Science Research Considerations},
	author       = {Muhammad, Lutfiyya N.},
	year         = 2023,
	journal      = {The Journal of Clinical Investigation},
	publisher    = {American Society for Clinical Investigation},
	volume       = 133,
	number       = 11,
	pages        = {e171058},
	doi          = {10.1172/jci171058}
}

@book{murray2019sound,
	title        = {Sound Design Theory and Practice: Working with Sound},
	author       = {Murray, Leo},
	year         = 2019,
	publisher    = {Routledge},
	doi          = {10.4324/9781315647517}
}

@inproceedings{ni2022expanding,
	title        = {Expanding Language-Image Pretrained Models for General Video Recognition},
	author       = {Ni, Bolin and Peng, Houwen and Chen, Minghao and Zhang, Songyang and Meng, Gaofeng and Fu, Jianlong and Xiang, Shiming and Ling, Haibin},
	year         = 2022,
	booktitle    = {European Conference on Computer Vision},
	pages        = {1--18},
	doi          = {10.1007/978-3-031-19772-7_1},
	organization = {Springer}
}

@article{norman2010likert,
	title        = {Likert Scales, Levels of Measurement and the ``Laws'' of Statistics},
	author       = {Norman, Geoff},
	year         = 2010,
	journal      = {Advances in Health Sciences Education},
	publisher    = {Springer},
	volume       = 15,
	number       = 5,
	pages        = {625--632},
	doi          = {10.1007/s10459-010-9222-y}
}

@inproceedings{oh2018lead,
	title        = {I Lead, You Help but Only with Enough Details: Understanding User Experience of Co-Creation with Artificial Intelligence},
	author       = {Oh, Changhoon and Song, Jungwoo and Choi, Jinhan and Kim, Seonghyeon and Lee, Sungwoo and Suh, Bongwon},
	year         = 2018,
	booktitle    = {Proceedings of the 2018 CHI Conference on Human Factors in Computing Systems},
	pages        = {1--13},
	doi          = {10.1145/3173574.3174223}
}

@preprint{polyak2024movie,
	title        = {Movie Gen: A Cast of Media Foundation Models},
	author       = {Polyak, Adam and Zohar, Amit and Brown, Andrew and Tjandra, Andros and Sinha, Animesh and Lee, Ann and Vyas, Apoorv and Shi, Bowen and Ma, Chih-Yao and Chuang, Ching-Yao and others},
	year         = 2024,
	archiveprefix = {arXiv},
	eprint       = {2410.13720},
	primaryclass = {cs.CV},
	doi          = {10.48550/arXiv.2410.13720}
}

@inproceedings{ren2024timechat,
	title        = {{TimeChat}: A Time-sensitive Multimodal Large Language Model for Long Video Understanding},
	author       = {Ren, Shuhuai and Yao, Linli and Li, Shicheng and Sun, Xu and Hou, Lu},
	year         = 2024,
	booktitle    = {Proceedings of the IEEE/CVF Conference on Computer Vision and Pattern Recognition (CVPR)},
	pages        = {14313--14323},
	doi          = {10.1109/CVPR52733.2024.01357}
}

@article{scurto2021designing,
  title        = {Designing Deep Reinforcement Learning for Human Parameter Exploration},
  author       = {Scurto, Hugo and Van Kerrebroeck, Bavo and Caramiaux, Baptiste and Bevilacqua, Fr{\'e}d{\'e}ric},
  year         = {2021},
  journal      = {ACM Transactions on Computer-Human Interaction},
  publisher    = {ACM},
  volume       = {28},
  number       = {1},
  pages        = {1--35},
  doi          = {10.1145/3414472}
}

@preprint{shan2025hunyuanvideo,
	title        = {{HunyuanVideo-Foley}: Multimodal Diffusion with Representation Alignment for High-Fidelity Foley Audio Generation},
	author       = {Shan, Sizhe and Li, Qiulin and Cui, Yutao and Yang, Miles and Wang, Yuehai and Yang, Qun and Zhou, Jin and Zhong, Zhao},
	year         = 2025,
	archiveprefix = {arXiv},
	eprint       = {2508.16930},
	primaryclass = {cs.SD},
	doi          = {10.48550/arXiv.2508.16930}
}

@article{shneiderman2007creativity,
	title        = {Creativity Support Tools: Accelerating Discovery and Innovation},
	author       = {Shneiderman, Ben},
	year         = 2007,
	month        = dec,
	issue_date   = {December 2007},
	journal      = {Commun. ACM},
	publisher    = {Association for Computing Machinery},
	address      = {New York, NY, USA},
	volume       = 50,
	number       = 12,
	pages        = {20--32},
	numpages     = 13,
	issn         = {0001-0782},
	url          = {https://doi.org/10.1145/1323688.1323689},
	doi          = {10.1145/1323688.1323689}
}

@article{sider2003if,
	title        = {If You Wish to See, Listen: The Role of Sound Design},
	author       = {Sider, Larry},
	year         = 2003,
	journal      = {Journal of Media Practice},
	publisher    = {Taylor \& Francis},
	volume       = 4,
	number       = 1,
	pages        = {5--16},
	doi          = {10.1386/jmpr.4.1.5/0}
}

@book{sonnenschein2001sound,
	title        = {Sound Design: The Expressive Power of Music, Voice, and Sound Effects in Cinema},
	author       = {Sonnenschein, David},
	year         = 2001,
	publisher    = {Michael Wiese Productions},
	address      = {Studio City, CA},
	isbn         = {9780941188265}
}

@article{stickland2022professional,
	title        = {Professional Views of Digital Audio Workstations and Collaborative Audio Mixing},
	author       = {Stickland, Scott and Athauda, Rukshan and Scott, Nathan},
	year         = 2022,
	journal      = {Chroma: Journal of the Australasian Computer Music Association},
	volume       = 38,
	number       = 1,
	doi          = {10.5281/zenodo.6854136}
}

@inproceedings{sun2019videobert,
	title        = {{VideoBERT}: A Joint Model for Video and Language Representation Learning},
	author       = {Sun, Chen and Myers, Austin and Vondrick, Carl and Murphy, Kevin and Schmid, Cordelia},
	year         = 2019,
	booktitle    = {Proceedings of the IEEE/CVF International Conference on Computer Vision},
	pages        = {7463--7472},
	doi          = {10.1109/iccv.2019.00756}
}

@article{tracy2009authentic,
	title        = {Authentic and Hubristic Pride: The Affective Core of Self-Esteem and Narcissism},
	author       = {Tracy, Jessica L and Cheng, Joey T and Robins, Richard W and Trzesniewski, Kali H},
	year         = 2009,
	journal      = {Self and Identity},
	publisher    = {Taylor \& Francis},
	volume       = 8,
	number       = {2-3},
	pages        = {196--213},
	doi          = {10.1080/15298860802505053}
}

@article{vaismoradi2016theme,
	title        = {Theme Development in Qualitative Content Analysis and Thematic Analysis},
	author       = {Vaismoradi, Mojtaba and Jones, Jacqueline and Turunen, Hannele and Snelgrove, Sherrill},
	year         = 2016,
	journal      = {Journal of Nursing Education and Practice},
	publisher    = {Sciedu Press},
	volume       = 6,
	number       = 5,
	doi          = {10.5430/jnep.v6n5p100}
}

@article{van2004psychological,
	title        = {Psychological Ownership and Feelings of Possession: Three Field Studies Predicting Employee Attitudes and Organizational Citizenship Behavior},
	author       = {Van Dyne, Linn and Pierce, Jon L},
	year         = 2004,
	journal      = {Journal of Organizational Behavior},
	publisher    = {Wiley Online Library},
	volume       = 25,
	number       = 4,
	pages        = {439--459},
	doi          = {10.1002/job.249}
}

@inproceedings{viertola2025temporally,
  author={Viertola, Ilpo and Iashin, Vladimir and Rahtu, Esa},
  booktitle={ICASSP 2025 - 2025 IEEE International Conference on Acoustics, Speech and Signal Processing (ICASSP)}, 
  title={Temporally Aligned Audio for Video with Autoregression}, 
  year={2025},
  volume={},
  number={},
  pages={1-5},
  doi={10.1109/ICASSP49660.2025.10890587}}

@inproceedings{wang2024frieren,
	title        = {Frieren: Efficient Video-to-Audio Generation Network with Rectified Flow Matching},
	author       = {Wang, Yongqi and Guo, Wenxiang and Huang, Rongjie and Huang, Jiawei and Wang, Zehan and You, Fuming and Li, Ruiqi and Zhao, Zhou},
	year         = 2024,
	booktitle    = {Advances in Neural Information Processing Systems},
	editor       = {A. Globerson and L. Mackey and D. Belgrave and A. Fan and U. Paquet and J. Tomczak and C. Zhang},
	volume       = 37,
	pages        = {128118--128138},
	publisher    = {Curran Associates, Inc.},
	doi          = {10.52202/079017-4068}
}

@article{williams1949experimental,
	title        = {Experimental Designs Balanced for the Estimation of Residual Effects of Treatments},
	author       = {Williams, Evan James},
	year         = 1949,
	journal      = {Australian Journal of Scientific Research Series A: Physical Sciences},
	publisher    = {CSIRO Publishing},
	volume       = 2,
	number       = 2,
	pages        = {149--168},
	doi          = {10.1071/ch9490149}
}

@inproceedings{wu2021ai,
	title        = {AI Creativity and the Human-AI Co-Creation Model},
	author       = {Wu, Zhuohao and Ji, Danwen and Yu, Kaiwen and Zeng, Xianxu and Wu, Dingming and Shidujaman, Mohammad},
	year         = 2021,
	booktitle    = {International Conference on Human-Computer Interaction},
	pages        = {171--190},
	doi          = {10.1007/978-3-030-78462-1_13},
	organization = {Springer}
}

@inproceedings{wu2022wav2clip,
  title     = {Wav2CLIP: Learning Robust Audio Representations from CLIP},
  author    = {Wu, Ho-Hsiang and Seetharaman, Prem and Kumar, Kundan and Bello, Juan Pablo},
  booktitle = {ICASSP 2022 -- 2022 IEEE International Conference on Acoustics, Speech and Signal Processing (ICASSP)},
  pages     = {4563--4567},
  year      = {2022},
  publisher = {IEEE},
  doi       = {10.1109/ICASSP43922.2022.9747669}
}

@inproceedings{xing2024seeing,
	title        = {Seeing and Hearing: Open-domain Visual-Audio Generation with Diffusion Latent Aligners},
	author       = {Xing, Yazhou and He, Yingqing and Tian, Zeyue and Wang, Xintao and Chen, Qifeng},
	year         = 2024,
	booktitle    = {2024 IEEE/CVF Conference on Computer Vision and Pattern Recognition (CVPR)},
	pages        = {7151--7161},
	doi          = {10.1109/cvpr52733.2024.00683}
}

@inproceedings{xu2021videoclip,
	title        = {{VideoCLIP}: Contrastive Pre-Training for Zero-Shot Video-Text Understanding},
	author       = {Xu, Hu and Ghosh, Gargi and Huang, Po-Yao and Okhonko, Dmytro and Aghajanyan, Armen and Metze, Florian and Zettlemoyer, Luke and Feichtenhofer, Christoph},
	year         = 2021,
	booktitle    = {Proceedings of the 2021 Conference on Empirical Methods in Natural Language Processing},
	pages        = {6787--6800},
	doi          = {10.18653/v1/2021.emnlp-main.544}
}

@book{yewdall2012practical,
  title     = {The Practical Art of Motion Picture Sound},
  author    = {Yewdall, David Lewis},
  year      = {2012},
  publisher = {Routledge},
  edition   = {4},
  doi       = {10.4324/9780240815237}
}

@inproceedings{yoo2026soundstager,
	title        = {{SoundStager}: Interactive Design of Story-Driven {GenAI} Soundscapes for Video},
	author       = {Yoo, Suhyeon and Hernandez Santisteban, Adolfo and Seetharaman, Prem and Salamon, Justin and Nieto, Oriol and Truong, Anh},
	year         = 2026,
	isbn         = {9798400722783},
	publisher    = {Association for Computing Machinery},
	address      = {New York, NY, USA},
	url          = {https://doi.org/10.1145/3772318.3790870},
	doi          = {10.1145/3772318.3790870},
	booktitle    = {Proceedings of the 2026 CHI Conference on Human Factors in Computing Systems},
	articleno    = 438,
	numpages     = 26,
	location     = {Barcelona, Spain},
	series       = {CHI '26}
}

@inproceedings{yuan2022wordcraft,
	title        = {Wordcraft: Story Writing With Large Language Models},
	author       = {Yuan, Ann and Coenen, Andy and Reif, Emily and Ippolito, Daphne},
	year         = 2022,
	isbn         = {9781450391443},
	publisher    = {Association for Computing Machinery},
	address      = {New York, NY, USA},
	url          = {https://doi.org/10.1145/3490099.3511105},
	doi          = {10.1145/3490099.3511105},
	booktitle    = {Proceedings of the 27th International Conference on Intelligent User Interfaces},
	pages        = {841--852},
	numpages     = {12},
	location     = {Helsinki, Finland},
	series       = {IUI '22}
}

@inproceedings{zeng2026generative,
	title        = {Generative {AI} in Game Sound Design: Practitioner Workflows, Challenges, and a Design Framework},
	author       = {Zeng, Junyi and Wang, Tianxiao and Diels, Cyriel and Asadipour, Ali},
	year         = 2026,
	isbn         = {9798400725838},
	publisher    = {Association for Computing Machinery},
	address      = {New York, NY, USA},
	url          = {https://doi.org/10.1145/3803784.3816821},
	doi          = {10.1145/3803784.3816821},
	booktitle    = {Proceedings of the 2026 Conference on Creativity and Cognition},
	pages        = {1337--1342},
	numpages     = 6,
	location     = {London, United Kingdom},
	series       = {C\&C '26}
}

@inproceedings{zhang2021cosmic,
	title        = {{COSMIC}: A Conversational Interface for Human-AI Music Co-Creation},
	author       = {Zhang, Yixiao and Xia, Gus and Levy, Mark and Dixon, Simon},
	year         = 2021,
	booktitle    = {Proceedings of the International Conference on New Interfaces for Musical Expression},
	doi          = {10.21428/92fbeb44.110a7a32}
}

@article{zhang2026foleycrafter,
	title        = {{FoleyCrafter}: Bring Silent Videos to Life with Lifelike and Synchronized Sounds},
	author       = {Zhang, Yiming and Gu, Yicheng and Zeng, Yanhong and Xing, Zhening and Wang, Yuancheng and Wu, Zhizheng and Liu, Bin and Chen, Kai},
	year         = 2026,
	journal      = {International Journal of Computer Vision},
	publisher    = {Springer},
	volume       = 134,
	number       = 1,
	pages        = 46,
	doi          = {10.1007/s11263-025-02649-3}
}

@inproceedings{hayakawa2026stepbystep,
	title        = {Step-by-Step Video-to-Audio Synthesis via Negative Audio Guidance},
	author       = {Hayakawa, Akio and Ishii, Masato and Shibuya, Takashi and Mitsufuji, Yuki},
	year         = 2026,
	booktitle    = {Computer Vision -- ECCV 2026},
	editor       = {Favaro, Paolo and Kukelova, Zuzana and Maki, Atsuto and Rohrbach, Anna and Schindler, Konrad and Tombari, Federico},
	series       = {Lecture Notes in Computer Science},
	publisher    = {Springer Nature Switzerland},
	address      = {Cham},
	pages        = {681--698},
	doi          = {10.1007/978-3-032-37020-4_37},
	isbn         = {978-3-032-37020-4}
}

@inproceedings{zhang-etal-2025-orchestrating,
	title        = {Orchestrating Audio: Multi-Agent Framework for Long-Video Audio Synthesis},
	author       = {Zhang, Yehang and Xu, Xinli and Xu, Xiaojie and Zhang, Doudou and Liu, Li and Chen, Ying-Cong},
	year         = 2025,
	booktitle    = {Proceedings of the 2025 Conference on Empirical Methods in Natural Language Processing},
	publisher    = {Association for Computational Linguistics},
	address      = {Suzhou, China},
	pages        = {22267--22282},
	doi          = {10.18653/v1/2025.emnlp-main.1133},
	url          = {https://aclanthology.org/2025.emnlp-main.1133/}
}

@inproceedings{lee2026selva,
	title        = {Hear What Matters! Text-conditioned Selective Video-to-Audio Generation},
	author       = {Lee, Junwon and Nam, Juhan and Lee, Jiyoung},
	month        = {June},
	year         = 2026,
	booktitle    = {Proceedings of the IEEE/CVF Conference on Computer Vision and Pattern Recognition (CVPR)},
	pages        = {36680--36690},
	url          = {https://openaccess.thecvf.com/content/CVPR2026/html/Lee_Hear_What_Matters_Text-conditioned_Selective_Video-to-Audio_Generation_CVPR_2026_paper.html}
}

@inproceedings{takahashi2026mmaudiosep,
	title        = {{MMAudioSep}: Taming Video-to-Audio Generative Model Towards Video/Text-Queried Sound Separation},
	author       = {Takahashi, Akira and Takahashi, Shusuke and Mitsufuji, Yuki},
	year         = 2026,
	booktitle    = {ICASSP 2026 -- 2026 IEEE International Conference on Acoustics, Speech and Signal Processing (ICASSP)},
	publisher    = {IEEE},
	address      = {Barcelona, Spain},
	pages        = {15667--15671},
	doi          = {10.1109/ICASSP55912.2026.11462711}
}

@inproceedings{xie2024sonicvisionlm,
	title        = {{SonicVisionLM}: Playing Sound with Vision Language Models},
	author       = {Xie, Zhifeng and Yu, Shengye and He, Qile and Li, Mengtian},
	year         = 2024,
	booktitle    = {Proceedings of the IEEE/CVF Conference on Computer Vision and Pattern Recognition (CVPR)},
	address      = {Seattle, WA, USA},
	pages        = {26866--26875},
	doi          = {10.1109/CVPR52733.2024.02537}
}

@inproceedings{li2026foleydirector,
	title        = {{FoleyDirector}: Fine-Grained Temporal Steering for Video-to-Audio Generation via Structured Scripts},
	author       = {Li, You and Zhou, Dewei and Ma, Fan and Li, Fu and He, Dongliang and Yang, Yi},
	month        = {June},
	year         = 2026,
	booktitle    = {Proceedings of the IEEE/CVF Conference on Computer Vision and Pattern Recognition (CVPR)},
	pages        = {29254--29264},
	url          = {https://openaccess.thecvf.com/content/CVPR2026/html/Li_FoleyDirector_Fine-Grained_Temporal_Steering_for_Video-to-Audio_Generation_via_Structured_Scripts_CVPR_2026_paper.html}
}

@inproceedings{li2026foleydesigner,
	title        = {{FoleyDesigner}: Immersive Stereo Foley Generation with Precise Spatio-Temporal Alignment for Film Clips},
	author       = {Li, Mengtian and Dai, Kunyan and Ding, Yi and Ni, Ruobing and Zhang, Ying and Wang, Wenwu and Xie, Zhifeng},
	month        = {June},
	year         = 2026,
	booktitle    = {Proceedings of the IEEE/CVF Conference on Computer Vision and Pattern Recognition (CVPR)},
	pages        = {4291--4300},
	url          = {https://openaccess.thecvf.com/content/CVPR2026/html/Li_FoleyDesigner_Immersive_Stereo_Foley_Generation_with_Precise_Spatio-Temporal_Alignment_for_CVPR_2026_paper.html}
}

@misc{tateishi2026mmaudiolabel,
	title        = {{MMAudio-LABEL}: Audio Event Labeling via Audio Generation for Silent Video},
	author       = {Tateishi, Kazuya and Takahashi, Akira and Hiroe, Atsuo and Takeda, Hirofumi and Takahashi, Shusuke and Mitsufuji, Yuki},
	year         = 2026,
	eprint       = {2605.00495},
	archiveprefix = {arXiv},
	primaryclass = {cs.SD},
	doi          = {10.48550/arXiv.2605.00495},
	note         = {Presented at the CVPR 2026 Workshop on Sight and Sound}
}

@inproceedings{dagli2025see2sound,
	title        = {{SEE-2-SOUND}: Zero-Shot Spatial Environment-to-Spatial Sound},
	author       = {Dagli, Rishit and Prakash, Shivesh and Wu, Robert and Khosravani, Houman},
	year         = 2025,
	booktitle    = {Proceedings of the Special Interest Group on Computer Graphics and Interactive Techniques Conference Posters (SIGGRAPH Posters '25)},
	publisher    = {Association for Computing Machinery},
	address      = {New York, NY, USA},
	articleno    = 63,
	pages        = {1--2},
	doi          = {10.1145/3721250.3742965}
}

@misc{tao2026foleyomni,
	title        = {{Foley-Omni}: A Unified Multimodal Generation Model from Task-Level Audio Synthesis to Complete Video Soundtrack Generation},
	author       = {Tao, Ye and Liu, Lupeng and Xu, Xuenan and Feng, Jiasun and Wang, Jiarui and Qin, Ying and Mao, Shuiyang and Liu, Wei and Wang, Shuai},
	year         = 2026,
	eprint       = {2606.03672},
	archiveprefix = {arXiv},
	doi          = {10.48550/arXiv.2606.03672}
}

@misc{ning2026soundwich,
	title        = {Soundwich: Video Generation with Layered and Controllable Audio},
	author       = {Ning, Zhuo and Naghi Razlighi, AmirHossein and Polaczek, Sagi and Cohen-Or, Daniel and Mahdavi-Amiri, Ali},
	year         = 2026,
	eprint       = {2610.00691},
	archiveprefix = {arXiv},
	doi          = {10.48550/arXiv.2610.00691}
}

@misc{dahan2026sepgen,
	title        = {{SepGen}: Multi-Stem Audio-Video Separation and Generation in a Single Model},
	author       = {Dahan, Aviad and Khatib, Rajaei and Bitton, Yonatan and Szpektor, Idan and Wolf, Lior and Giryes, Raja},
	year         = 2026,
	eprint       = {2610.11361},
	archiveprefix = {arXiv},
	doi          = {10.48550/arXiv.2610.11361}
}

@inproceedings{gao2023precise,
	title        = {Precise Zero-Shot Dense Retrieval without Relevance Labels},
	author       = {Gao, Luyu and Ma, Xueguang and Lin, Jimmy and Callan, Jamie},
	year         = 2023,
	booktitle    = {Proceedings of the 61st Annual Meeting of the Association for Computational Linguistics (Volume 1: Long Papers)},
	publisher    = {Association for Computational Linguistics},
	address      = {Toronto, Canada},
	pages        = {1762--1777},
	doi          = {10.18653/v1/2023.acl-long.99}
}

@inproceedings{wu2026visret,
	title        = {{VisRet}: Visualization Improves Knowledge-Intensive Text-to-Image Retrieval},
	author       = {Wu, Di and Wan, Yixin and Chang, Kai-Wei},
	year         = 2026,
	booktitle    = {Proceedings of the 64th Annual Meeting of the Association for Computational Linguistics (Volume 1: Long Papers)},
	publisher    = {Association for Computational Linguistics},
	pages        = {25982--26001},
	doi          = {10.18653/v1/2026.acl-long.1192},
	url          = {https://aclanthology.org/2026.acl-long.1192}
}

@inproceedings{guinot2025gdretriever,
	title        = {{GD-Retriever}: Controllable Generative Text-Music Retrieval with Diffusion Models},
	author       = {Guinot, Julien and Quinton, Elio and Fazekas, Gy{\"o}rgy},
	year         = 2025,
	booktitle    = {Proceedings of the 26th International Society for Music Information Retrieval Conference (ISMIR)},
	address      = {Daejeon, South Korea},
	doi          = {10.5281/zenodo.17811364}
}

@inproceedings{zhang2020vroom,
	title        = {Vroom!: A Search Engine for Sounds by Vocal Imitation Queries},
	author       = {Zhang, Yichi and Hu, Junbo and Zhang, Yiting and Pardo, Bryan and Duan, Zhiyao},
	year         = 2020,
	booktitle    = {Proceedings of the 2020 Conference on Human Information Interaction and Retrieval (CHIIR '20)},
	publisher    = {Association for Computing Machinery},
	address      = {New York, NY, USA},
	pages        = {23--32},
	doi          = {10.1145/3343413.3377963}
}

@inproceedings{wilkins2023bridging,
	title        = {Bridging High-Quality Audio and Video via Language for Sound Effects Retrieval from Visual Queries},
	author       = {Wilkins, Julia and Salamon, Justin and Fuentes, Magdalena and Bello, Juan Pablo and Nieto, Oriol},
	year         = 2023,
	booktitle    = {2023 IEEE Workshop on Applications of Signal Processing to Audio and Acoustics (WASPAA)},
	publisher    = {IEEE},
	address      = {New Paltz, NY, USA},
	pages        = {1--5},
	doi          = {10.1109/WASPAA58266.2023.10248113}
}

@misc{wilkins2025patent,
	title        = {Multi-Modal Sound Effects Recommendation},
	author       = {Wilkins, Julia Lepley and Nieto-Caballero, Oriol and Salamon, Justin},
	year         = 2025,
	howpublished = {U.S. Patent 12,505,149 B2, assigned to Adobe Inc., granted December 23, 2025},
	url          = {https://patents.google.com/patent/US12505149B2/en}
}

@inproceedings{lin2023soundify,
	title        = {Soundify: Matching Sound Effects to Video},
	author       = {Lin, David Chuan-En and Germanidis, Anastasis and Valenzuela, Crist{\'o}bal and Shi, Yining and Martelaro, Nikolas},
	year         = 2023,
	booktitle    = {Proceedings of the 36th Annual ACM Symposium on User Interface Software and Technology (UIST '23)},
	publisher    = {Association for Computing Machinery},
	address      = {New York, NY, USA},
	pages        = {1--13},
	doi          = {10.1145/3586183.3606823}
}

@misc{garcia2026quap,
	title        = {Quality Audio Prototyping: A Prototype System for Unified Sound Retrieval and Procedural Generation},
	author       = {Garcia, Nelly and Bhattacharjee, Aditya and Mason-Williams, Gabryel and Mason-Williams, Israel and Benetos, Emmanouil and Reiss, Joshua},
	year         = 2026,
	eprint       = {2606.00629},
	archiveprefix = {arXiv},
	doi          = {10.48550/arXiv.2606.00629},
	note         = {Accepted at DAFx 2026}
}

@misc{ash2026doppelganger,
	title        = {Doppelganger: Sound Effects and Their Synthetic Twins},
	author       = {Ash, Elliott},
	year         = 2026,
	eprint       = {2607.04337},
	archiveprefix = {arXiv},
	doi          = {10.48550/arXiv.2607.04337}
}

@article{pierce2003state,
	title        = {The State of Psychological Ownership: Integrating and Extending a Century of Research},
	author       = {Pierce, Jon L. and Kostova, Tatiana and Dirks, Kurt T.},
	year         = 2003,
	journal      = {Review of General Psychology},
	volume       = 7,
	number       = 1,
	pages        = {84--107},
	doi          = {10.1037/1089-2680.7.1.84}
}

@inproceedings{kobiella2024machine,
	title        = {``If the Machine Is As Good As Me, Then What Use Am I?'' -- How the Use of {ChatGPT} Changes Young Professionals' Perception of Productivity and Accomplishment},
	author       = {Kobiella, Charlotte and Flores L{\'o}pez, Yarhy Said and Waltenberger, Franz and Draxler, Fiona and Schmidt, Albrecht},
	year         = 2024,
	booktitle    = {Proceedings of the 2024 CHI Conference on Human Factors in Computing Systems},
	publisher    = {Association for Computing Machinery},
	address      = {New York, NY, USA},
	pages        = {1--16},
	doi          = {10.1145/3613904.3641964}
}

@inproceedings{biermann2022tool,
	title        = {From Tool to Companion: Storywriters Want {AI} Writers to Respect Their Personal Values and Writing Strategies},
	author       = {Biermann, Oloff C. and Ma, Ning F. and Yoon, Dongwook},
	year         = 2022,
	booktitle    = {Proceedings of the 2022 ACM Designing Interactive Systems Conference (DIS '22)},
	publisher    = {Association for Computing Machinery},
	address      = {New York, NY, USA},
	pages        = {1209--1227},
	doi          = {10.1145/3532106.3533506}
}

@inproceedings{gero2023social,
	title        = {Social Dynamics of {AI} Support in Creative Writing},
	author       = {Gero, Katy Ilonka and Long, Tao and Chilton, Lydia B.},
	year         = 2023,
	booktitle    = {Proceedings of the 2023 CHI Conference on Human Factors in Computing Systems},
	publisher    = {Association for Computing Machinery},
	address      = {New York, NY, USA},
	pages        = {1--15},
	doi          = {10.1145/3544548.3580782}
}

@article{epstein2020credit,
	title        = {Who Gets Credit for {AI}-Generated Art?},
	author       = {Epstein, Ziv and Levine, Sydney and Rand, David G. and Rahwan, Iyad},
	year         = 2020,
	journal      = {iScience},
	volume       = 23,
	number       = 9,
	pages        = {101515},
	doi          = {10.1016/j.isci.2020.101515}
}

@online{web:sonicalchemist,
  author  = {{Sonomagic}},
  title   = {{Sonic Alchemist}},
  url     = {https://sonomagic.com/},
  urldate = {2026-09-10},
  lastaccessed = {September 10, 2026},
  year    = {2026}
}

@online{web:krotos,
  author  = {{Krotos Audio}},
  title   = {{Krotos Studio}},
  url     = {https://krotos.studio/},
  urldate = {2026-09-10},
  lastaccessed = {September 10, 2026},
  year    = {2026}
}

@online{web:reformerpro,
  author  = {{Krotos Audio}},
  title   = {{Reformer Pro}},
  url     = {https://www.krotosaudio.com/reformer-pro/},
  urldate = {2026-09-10},
  lastaccessed = {September 10, 2026},
  year    = {2026}
}

@online{web:adobefirefly,
  author  = {{Adobe}},
  title   = {{Adobe Firefly: Generate Sound Effects}},
  url     = {https://www.adobe.com/de/products/firefly/features/sound-effect-generator.html},
  urldate = {2026-09-10},
  lastaccessed = {September 10, 2026},
  year    = {2026}
}

@online{web:soundly,
  author  = {{Soundly}},
  title   = {{Soundly}},
  url     = {https://getsoundly.com/},
  urldate = {2026-09-10},
  lastaccessed = {September 10, 2026},
  year    = {2026}
}

@online{web:illugen,
  author  = {{Waves Audio}},
  title   = {{Waves ILLUGEN}},
  url     = {https://www.waves.com/illugen},
  urldate = {2026-09-10},
  lastaccessed = {September 10, 2026},
  year    = {2026}
}

@online{web:elevenlabs,
  author  = {{ElevenLabs}},
  title   = {{ElevenLabs Sound Effects}},
  url     = {https://elevenlabs.io/sound-effects},
  urldate = {2026-09-10},
  lastaccessed = {September 10, 2026},
  year    = {2026}
}

@online{web:audiokinetic,
  author  = {{Audiokinetic Inc.}},
  title   = {{Wwise 2025.1: Media Pool Similar Sound Search}},
  url     = {https://www.audiokinetic.com/en/community/blog/wwise-2025.1-media-pool-similar-sound-search/},
  urldate = {2026-09-10},
  lastaccessed = {September 10, 2026},
  year    = {2026}
}

@online{web:premiereextend,
  author  = {{Adobe}},
  title   = {{Adobe Premiere Pro: Generative Extend}},
  url     = {https://www.adobe.com/de/products/premiere/extend-video.html},
  urldate = {2026-09-10},
  lastaccessed = {September 10, 2026},
  year    = {2026}
}

@ArtifactSoftware{web:atlasti,
  author  = {{ATLAS.ti Scientific Software Development}},
  title   = {{Atlas.ti}},
  url     = {https://atlasti.com},
  urldate = {2026-09-10},
  lastaccessed = {September 10, 2026},
  year    = {2026}
}

@ArtifactSoftware{web:spss,
  author  = {{IBM Corporation}},
  title   = {{IBM SPSS Statistics 29}},
  url     = {https://www.ibm.com/products/spss-statistics},
  urldate = {2026-09-10},
  lastaccessed = {September 10, 2026},
  year    = {2026}
}

@online{web:bbcsfx,
  author  = {{BBC}},
  title   = {{BBC Sound Effects Archive}},
  url     = {https://sound-effects.bbcrewind.co.uk/},
  urldate = {2026-09-10},
  lastaccessed = {September 10, 2026},
  year    = {2026}
}

@online{web:bbcsfxlicense,
  author  = {{BBC}},
  title   = {{BBC Sound Effects Archive: Licensing}},
  url     = {https://sound-effects.bbcrewind.co.uk/licensing},
  urldate = {2026-09-10},
  lastaccessed = {September 10, 2026},
  year    = {2026}
}

@ArtifactSoftware{web:juce,
  author  = {{JUCE}},
  title   = {{JUCE}},
  url     = {https://juce.com/},
  urldate = {2026-09-10},
  lastaccessed = {September 10, 2026},
  year    = {2026}
}

@ArtifactSoftware{web:pace,
  author  = {{PACE Anti-Piracy}},
  title   = {{PACE Anti-Piracy}},
  url     = {https://paceap.com/},
  urldate = {2026-09-10},
  lastaccessed = {September 10, 2026},
  year    = {2026}
}

@ArtifactSoftware{web:ptsl,
  author  = {Hardt, Jamie},
  title   = {{py-ptsl: Python Interface to the Pro Tools Scripting SDK}},
  url     = {https://github.com/iluvcapra/py-ptsl},
  urldate = {2026-09-10},
  lastaccessed = {September 10, 2026},
  year    = {2026}
}

@online{web:sosci,
  author  = {{SoSci Survey}},
  title   = {{SoSci Survey}},
  url     = {https://www.soscisurvey.de/},
  urldate = {2026-09-10},
  lastaccessed = {September 10, 2026},
  year    = {2026}
}

@online{web:bvft,
  author  = {{Bundesverband Filmton}},
  title   = {{Bundesverband Filmton (BVFT)}},
  url     = {https://www.bvft.de/},
  urldate = {2026-09-10},
  lastaccessed = {September 10, 2026},
  year    = {2026}
}

@online{web:vdtwomen,
  title   = {{Women in Sound}},
  author  = {Kock, Maximilian},
  organization = {VDT Magazin, Verband Deutscher Tonmeister:innen},
  url     = {https://tonmeister.org/en/magazin/2023/3/women-in-sound/},
  urldate = {2026-09-10},
  lastaccessed = {September 10, 2026},
  year    = {2023}
}

@online{web:bigbuckbunny,
  author  = {{Blender Foundation}},
  title   = {{Big Buck Bunny}},
  url     = {https://www.bigbuckbunny.org/},
  urldate = {2026-11-10},
  lastaccessed = {November 10, 2026},
  year    = {2008},
  note    = {Open movie, licensed under CC BY 3.0}
}

@online{web:protools,
  author  = {{Avid Technology}},
  title   = {{Pro Tools}},
  url     = {https://www.avid.com/pro-tools},
  urldate = {2026-11-22},
  lastaccessed = {November 22, 2026},
  year    = {2026}
}

\appendix

\section{Questionnaire Items}
\label{app:questionnaire-items}
\textit{All items in the following that have an identifier that ends with "\_rev" are reversed items.} The questionnaire was offered bilingually in German and English; items are reported here in English. The \gls{csi}~\cite{cherry2014quantifying} and the \gls{sus}~\cite{brooke1996sus} followed their published item wordings, translated for the German version and adapted in response format (0--10 agreement scale), and are therefore not repeated here; this appendix lists the adapted and self-developed measures.

\hypertarget{DT_items}{\paragraph{Demographics and Technical Setup (DT):}}
\begin{quote}
    \textit{The following questions cover basic demographic information, work experience and your technical setup for this study. Please answer the following questions:}
\end{quote}
\begin{quote}
    \textbf{DT1:} What is your age?
\end{quote}
\begin{quote}
    \textbf{DT2:} What is your gender?
\end{quote}
\begin{quote}
    \textbf{DT3:} How many years have you been working as a sound designer in film production?
\end{quote}
\begin{quote}
    \textbf{DT4:} Have you worked as a sound designer in any other area besides film? If so, how many years?
\end{quote}
\begin{quote}
    \textbf{DT5:} Which Operating System (OS) are you using for this study?
\end{quote}
\begin{quote}
    \textbf{DT6:} Which version of Avid Pro Tools are you using for this study?
\end{quote}

\hypertarget{PA_items}{\paragraph{Perceived Authorship (PA):}}
\begin{quote}
    \textit{Think about the sound design you just created in this task. The following questions concern the extent to which you perceive yourself as the author of this sound design and the extent to which you believe you should receive creator credit for it. Please rate your agreement with the following statements (0 = strongly disagree, 10 = strongly agree):}
\end{quote}
\begin{quote}
    \textbf{PA1:} My name should appear in the end credits for the sound design of this scene.
\end{quote}
\begin{quote}
    \textbf{PA2:} I substantially shaped this sound design.
\end{quote}
\begin{quote}
    \textbf{PA3\_rev:} I am NOT the main contributor to this sound design.
\end{quote}

\hypertarget{PO_items}{\paragraph{Psychological Ownership (PO):}}
\begin{quote}
    \textit{Think about the sound design you just created in this task, and the experiences and feelings associated with the concept of personal ownership. Think of psychological ownership as having possessive feelings toward the sound design result, perceiving it as \enquote{yours}. Please rate your agreement with the following statements (0 = strongly disagree, 10 = strongly agree):}
\end{quote}
\begin{quote}
    \textbf{PO1:} I feel a very high degree of personal ownership for this sound design.
\end{quote}
\begin{quote}
    \textbf{PO2:} This sound design feels like it belongs to me.
\end{quote}
\begin{quote}
    \textbf{PO3\_rev:} It is HARD for me to think about this sound design as MINE.
\end{quote}

\hypertarget{EX_items}{\paragraph{Expressiveness (EX):}}
\begin{quote}
    \textit{Think about the sound design you just created in this task. Please rate your agreement with the following statements (0 = strongly disagree, 10 = strongly agree):}
\end{quote}
\begin{quote}
    \textbf{EX1:} I was able to be very creative while doing the activity inside this tool.
\end{quote}
\begin{quote}
    \textbf{EX2:} The tool allowed me to be very expressive.
\end{quote}
\begin{quote}
    \textbf{EX3:} I was able to express my creative goals with the tool.
\end{quote}

\hypertarget{AP_items}{\paragraph{Authentic Pride (AP):}}
\begin{quote}
    \textit{Think about the sound design you just created in this task. Please rate your agreement with the following statements (0 = strongly disagree, 10 = strongly agree):}
\end{quote}
\begin{quote}
    \textbf{AP1:} I'm proud of the resulting sound design.
\end{quote}
\begin{quote}
    \textbf{AP2:} I feel like I created the best possible sound design.
\end{quote}
\begin{quote}
    \textbf{AP3\_rev:} I feel disappointed with the resulting sound design.
\end{quote}

\hypertarget{TAM_items}{\paragraph{Technology Acceptance Model (TAM):}}
\begin{quote}
    \textit{Think about working with the tool you just used in this part of the study. Please rate your agreement with the following statements (0 = strongly disagree, 10 = strongly agree):}
\end{quote}
\begin{quote}
    \textbf{TAM\_PerceivedUsefulness1:} I would find this type of support useful in my job.
\end{quote}
\begin{quote}
    \textbf{TAM\_PerceivedUsefulness2:} Using this type of support would make it easier to do my job.
\end{quote}
\begin{quote}
    \textbf{TAM\_PerceivedUsefulness3:} Using this type of support in my job would enable me to accomplish tasks more quickly.
\end{quote}
\begin{quote}
    \textbf{TAM\_PerceivedEaseOfUse1:} I would find this type of support easy to use.
\end{quote}
\begin{quote}
    \textbf{TAM\_PerceivedEaseOfUse2:} I would find it easy to get this type of support to do what I want it to do.
\end{quote}
\begin{quote}
    \textbf{TAM\_PerceivedEaseOfUse3:} My interaction with this type of support would be clear and understandable.
\end{quote}
\begin{quote}
    \textbf{TAM\_Willingness1:} Given the choice, I would use this type of support in my professional work.
\end{quote}
\begin{quote}
    \textbf{TAM\_Willingness2\_rev:} I feel like I would make myself obsolete by using this type of AI support in my work.
\end{quote}
\begin{quote}
    \textbf{TAM\_Willingness3\_rev:} I feel like using this type of AI support would change my job too much.
\end{quote}
\textit{Note: the three willingness items did not form a reliable scale in our sample ($\alpha = .507$); behavioural intention (Willingness1) and perceived professional threat (Willingness2\_rev, Willingness3\_rev) behaved as distinct constructs and are reported separately (Section~\ref{sec:results}). They should not be reused as a single willingness-to-use scale.}

\hypertarget{QF_items}{\paragraph{Qualitative Feedback (QF):}}
\begin{quote}
    \textit{There are no right or wrong answers. We are interested in what worked well, what did not, and what would make AI support in general enriching in professional film sound design workflows. Please be as specific as you can (short examples are welcome). You can leave a question blank if you have nothing to add. Please answer the following questions:}
\end{quote}
\begin{quote}
    \textbf{QF1:} Were there any situations in which the tool was particularly helpful or bothersome?
\end{quote}
\begin{quote}
    \textbf{QF2:} What requirements would the tool and/or its outputs have to meet for you to use it in a professional project? 
\end{quote}
\begin{quote}
    \textbf{QF3:} Do you have any further feedback?
\end{quote}

\hypertarget{SR_items}{\paragraph{Self-report (SR):}}
\begin{quote}
    \textit{How did you participate in this study?}
\end{quote}
\begin{quote}
    \textbf{SR:} I did use the plugin || I did not use the plugin, I answered the questions based on the example videos
\end{quote}

\hypertarget{FU_items}{\paragraph{Follow-up Survey (FU):}}
\begin{quote}
    \textit{The follow-up survey (Section~\ref{subsec:followup-method}) was conducted in German; items are translated here. Each of the four demonstrations (spotting, recommendation, generation, hybrid mode) was followed by the prompt \enquote{Based on this video:}. FU1 and FU2 were asked for every function, FU3 to FU5 for the hybrid mode only, all on a 0--10 scale.}
\end{quote}
\begin{quote}
    \textbf{FU1:} Compared with the version I used in the study, this function is now \ldots\ (0 = clearly worse, 5 = unchanged, 10 = clearly better). For the hybrid mode: Compared with the plugin I used in the study, with spotting, recommendation, and generation as separate functions, the hybrid mode is, for my work, \ldots
\end{quote}
\begin{quote}
    \textbf{FU2:} I could imagine using this function in a real project. (0 = strongly disagree, 10 = strongly agree; likewise FU3 to FU5)
\end{quote}
\begin{quote}
    \textbf{FU3:} That the result comes as one track per sound event matters to me.
\end{quote}
\begin{quote}
    \textbf{FU4:} That the delivered sounds are library recordings and not generated sounds matters to me.
\end{quote}
\begin{quote}
    \textbf{FU5:} If I continue working with this result, the sound design still remains mine.
\end{quote}
\begin{quote}
    \textbf{FU6:} Would anything still keep you from using the hybrid mode or the revised individual functions in your everyday work? (open)
\end{quote}

\section{Code Systems of the Thematic Analyses}
\label{app:codes}
Both analyses followed Braun and Clarke's six-phase approach~\cite{braun2006using} with a semantic coding strategy; themes were developed through iterative clustering and thematic mapping. Table~\ref{tab:codes} lists the code system of the five formative expert interviews, Table~\ref{tab:codes_qf} the code system of the open-ended study feedback.

\begin{table*}[t]
  \centering
  \caption{Themes, subthemes, and codes from the thematic analysis of the five
    expert interviews, derived through iterative clustering and thematic
    mapping~\cite{vaismoradi2016theme}.}
  \label{tab:codes}
  \Description{Three columns holding the interview coding frame: theme, subtheme,
    and codes. Four themes, separated by rules, hold eight subthemes.
    Theme 0 covers participant details; theme 1 working as a sound
    designer in film production, from the tool kit through core
    practices to common challenges; theme 2 envisioning AI support, its
    application areas and design preferences; theme 3 attitudes toward
    AI, from positive aspects through skepticism and job replacement to
    a subtheme on creative control, authorship and ownership.}
  \footnotesize
  \setlength{\tabcolsep}{5pt}
  \renewcommand{\arraystretch}{1.15}
  \begin{tabular}{@{}p{0.1774\linewidth} p{0.2232\linewidth} p{0.5494\linewidth}@{}}
    \toprule
    \textbf{Theme} & \textbf{Subtheme} & \textbf{Codes} \\
    \midrule
    0.~Participant details
      & 0.0 Participant details
      & Age; working experience; background; past projects; roles in the sound design process \\
    \midrule
    1.~Working as a sound designer in film production
      & 1.1 A sound designer's tool kit
      & Employed software; employed AI tools \\
      & 1.2 Core practices and processes
      & Searching for sounds; creating sounds; editing sounds; restoring and saving sounds; localization and timestamping; less creative work and tedious tasks \\
      & 1.3 Common challenges in practice
      & Time and budget; inspiration and recommendation; creating non-existing sounds; working with supplied sounds; working with directors \\
    \midrule
    2.~Envisioning AI support for film sound design
      & 2.1 Application areas for AI support
      & Ideas for AI tools; prototyping with AI; AI for inspiration; AI-based ambience creation; AI-based Foley creation; AI voices; AI-based localization and timestamping; AI-based sound recommendation; AI for automating repetitive tasks \\
      & 2.2 Design preferences and expectations
      & Preferences and design considerations; dialogue with AI \\
    \midrule
    3.~Sound designers' attitudes and expectations toward AI
      & 3.1 AI in the eyes of sound designers
      & Experiences with AI tools; positive aspects of AI; capacities of AI and its limitations; skepticism toward AI; threatening consequences of AI; replacement of jobs by AI; uncertainty about \enquote{is it AI?} \\
      & 3.2 Control, authorship, and ownership
      & Creative control; authorship; ownership \\
    \bottomrule
  \end{tabular}
\end{table*}

\begin{table*}[t]
  \centering
  \caption{Themes, subthemes, and codes from the thematic analysis of the
    open-ended feedback after free testing, derived through iterative clustering
    and thematic mapping~\cite{vaismoradi2016theme}.}
  \label{tab:codes_qf}
  \Description{Three columns holding the coding frame of the free-testing feedback:
    theme, subtheme, and codes. Four themes, separated by rules, hold
    eight subthemes: usefulness in bounded and preparatory tasks,
    covering Foley, synchronization and inspiration; requirements for
    control and outputs, covering steerability, input adherence and
    output quality; workflow friction and prototype limitations,
    covering speed, prompting effort and technical immaturity; and AI as
    assistance rather than creative replacement, contrasting acceptance
    for tedious tasks with resistance to AI taking over creative work.}
  \footnotesize
  \setlength{\tabcolsep}{5pt}
  \renewcommand{\arraystretch}{1.15}
  \begin{tabular}{@{}p{0.1774\linewidth} p{0.2518\linewidth} p{0.5208\linewidth}@{}}
    \toprule
    \textbf{Theme} & \textbf{Subtheme} & \textbf{Codes} \\
    \midrule
    1.~Usefulness in bounded and preparatory tasks
      & 1.1 Usefulness in simple, bounded, and timing-related tasks
      & Helpful for Foley / body motion; helpful for simple or bounded tasks; helpful for synchronization / timing \\
      & 1.2 Value as support, inspiration, and preparation
      & Helpful as inspiration; helpful as supporting tool; tool has potential; spotting helpful \\
    \midrule
    2.~Requirements for control and outputs
      & 2.1 Need for stronger control and steerability
      & Insufficient control over results; need for sound category distinction; needs better input (scene / prompt) adherence; needs finer control and refinement; needs iterations on outputs; too random \\
      & 2.2 Need for higher-quality and professionally usable outputs
      & Insufficient output quality; not synchronous enough; needs cleaner outputs; needs layers in outputs; professional output format needed \\
    \midrule
    3.~Workflow friction and prototype limitations
      & 3.1 Workflow overhead and speed as barriers to practicability
      & Longer inputs wanted; needs faster analysis / generation; no workflow advantage / results not worth effort; prompting every scene / cut too much effort; too much trial and error \\
      & 3.2 Perceived usefulness reduced by prototype limitations
      & Lack of output preview; sound library too small; technical immaturity; usability problems; future feature ideas; spotting improvement ideas \\
    \midrule
    4.~AI as assistance, not creative replacement
      & 4.1 Acceptance of AI for tedious and supportive tasks
      & AI for tedious / non-creative tasks \\
      & 4.2 Resistance to AI taking over creative work
      & AI should not replace creative work; skepticism toward AI; threatening consequences of AI \\
    \bottomrule
  \end{tabular}
\end{table*}

\section{Guided Study Part: Per-Condition Descriptives}
\label{app:descriptives}
Table~\ref{tab:guided} reports the condition means, standard deviations, and omnibus tests per construct; the corresponding post-hoc contrasts are reported in Table~\ref{tab:posthoc} in the main text.

\begin{table}[H]
  \centering
  \caption{Guided study part: condition means (\textit{SD}) on the 0--10 scale and
    within-subject omnibus tests, $N=13$. Mauchly's test was non-significant
    throughout; for expressiveness it was borderline ($p=.054$) and
    $\varepsilon$ lowest, so the Greenhouse--Geisser corrected $p$ is reported
    there.}
  \label{tab:guided}
  \Description{Eight columns and four rows, one per construct. Each row gives the
    four condition means with the standard deviation beneath, then the
    omnibus F, partial eta squared, and Mauchly's epsilon. Means in
    order B0, T1, T2, T3: authorship 8.69, 5.00, 5.23, 8.21 with F 16.43
    and eta squared .578; ownership 8.44, 3.69, 4.13, 7.31 with F 15.63
    and .566; expressiveness 7.21, 3.15, 4.72, 6.51 with F 6.20 and
    .341; pride 7.03, 1.97, 2.92, 6.97 with F 26.48 and .688.}
  \footnotesize
  \setlength{\tabcolsep}{3pt}
  \renewcommand{\arraystretch}{1.2}
  \begin{tabular}{@{}l cccc r@{\hspace{12pt}} r r@{}}
  \toprule
    & \textbf{B0} & \textbf{T1} & \textbf{T2} & \textbf{T3}
    & \textbf{$F$} & \textbf{$\eta_p^2$} & \textbf{$\varepsilon$} \\
    \midrule
    Perceived authorship & 8.69 & 5.00 & 5.23 & 8.21 & 16.43\rlap{$^{***}$} & .578 & .91 \\
                         & \tiny(2.00) & \tiny(2.87) & \tiny(2.70) & \tiny(2.04) & & & \\[1pt]
    Psych.\ ownership    & 8.44 & 3.69 & 4.13 & 7.31 & 15.63\rlap{$^{***}$} & .566 & .98 \\
                         & \tiny(2.25) & \tiny(2.74) & \tiny(2.83) & \tiny(2.68) & & & \\[1pt]
    Expressiveness       & 7.21 & 3.15 & 4.72 & 6.51 & \phantom{0}6.20\rlap{$^{**}$} & .341 & .62 \\
                         & \tiny(3.40) & \tiny(2.96) & \tiny(2.78) & \tiny(2.64) & & & \\[1pt]
    Authentic pride      & 7.03 & 1.97 & 2.92 & 6.97 & 26.48\rlap{$^{***}$} & .688 & .72 \\
                         & \tiny(2.88) & \tiny(2.80) & \tiny(3.00) & \tiny(2.77) & & & \\
    \bottomrule
  \end{tabular}

  \vspace{2pt}
  {\scriptsize $F$ tests on $df=3,36$ except expressiveness, which is
   Greenhouse--Geisser corrected ($\varepsilon=.62$): $F(1.84, 22.13)=6.20$,
   $p=.008$. B0 = baseline (no support),
   T1 = sound recommendation, T2 = audio generation, T3 = spotting support.
   $^{**}p<.01$, $^{***}p<.001$.}
\end{table}

\section{Model Checkpoints and Default Inference Parameters}
\label{app:params}
Both generation backends ran locally with the following checkpoints and API-call defaults (Table~\ref{tab:params}). Half precision refers to bfloat16.

\begin{table}[H]
  \centering
  \caption{Generation backends as deployed in the study.}
  \label{tab:params}
  \Description{Three columns comparing the two generation backends across seven
    parameters. MMAudio ran the large 44k version 2 checkpoint with seed
    42, 25 inference steps, guidance strength 4.0 and FLAC output at
    44.1 kHz. HunyuanVideo-Foley ran the xxl checkpoint, xl as the
    alternative, with seed 0, 50 steps, guidance strength 4.5 and WAV
    output at 48 kHz. Both ran in bfloat16 and auto-detected the
    duration from the video.}
  \footnotesize
  \renewcommand{\arraystretch}{1.15}
  \begin{tabular}{@{}lll@{}}
    \toprule
    & \textbf{MMAudio} & \textbf{HunyuanVideo-Foley} \\
    \midrule
    Checkpoint & \texttt{large\_44k\_v2} & \texttt{xxl} (alternative: \texttt{xl}) \\
    Seed & 42 & 0 \\
    Inference steps & 25 & 50 \\
    Guidance strength & 4.0 & 4.5 \\
    Output format & FLAC (44.1\,kHz)\textsuperscript{a} & WAV (48\,kHz) \\
    Precision & bfloat16 & bfloat16 \\
    Duration & auto-detected from video & auto-detected from video \\
    \bottomrule
  \end{tabular}

  \vspace{2pt}
  {\scriptsize \textsuperscript{a}\,Upsampled to 24-bit PCM WAV at 48\,kHz
   before import, for Pro Tools workflow compatibility.}
\end{table}

\end{document}